\pdfoutput=1
\documentclass[11pt]{article}
\usepackage[T1]{fontenc}
\usepackage[utf8]{inputenc}
\usepackage{lmodern}
\usepackage[margin=1in]{geometry}
\usepackage{amsmath,amssymb,amsthm,mathtools}
\usepackage{booktabs,array,enumitem}
\usepackage[numbers,sort&compress]{natbib}
\usepackage{microtype}
\usepackage{xcolor}
\usepackage{tikz}
\usetikzlibrary{arrows.meta,backgrounds}
\usepackage[colorlinks=true,linkcolor=blue!55!black,citecolor=blue!55!black,urlcolor=blue!55!black]{hyperref}
\usepackage[nameinlink,noabbrev]{cleveref}
\setlist[enumerate]{itemsep=0.2em,topsep=0.3em}
\newtheorem{theorem}{Theorem}[section]
\newtheorem{lemma}[theorem]{Lemma}
\newtheorem{proposition}[theorem]{Proposition}
\newtheorem{corollary}[theorem]{Corollary}
\theoremstyle{definition}

\theoremstyle{remark}

\newcommand{\MM}{\mathcal M}
\newcommand{\NP}{\mathsf{NP}}

\newcommand{\STwo}{\Sigma_2^{\mathsf P}}
\newcommand{\PTwo}{\Pi_2^{\mathsf P}}
\newcommand{\gf}{\operatorname{gf}}
\newcommand{\cf}{\operatorname{cf}}
\newcommand{\af}{\operatorname{af}}
\newcommand{\Af}{\operatorname{Af}}
\newcommand{\gext}{\operatorname{gext}}
\newcommand{\cext}{\operatorname{cext}}
\newcommand{\MF}{\textup{\textsc{Max-Forcing}}}
\newcommand{\MAF}{\textup{\textsc{Max-Anti-Forcing}}}
\newcommand{\GF}{\textup{\textsc{Global-Forcing}}}
\newcommand{\CF}{\textup{\textsc{Complete-Forcing}}}

\title{On the Complexity of Forcing and Anti-Forcing Parameters of Graphs\thanks{This research was partially supported by the National Natural Science Foundation of China (Nos. 12261071 and 12661066)}}
\author{Huazhong L\"{u}$^{1}$, Kai Deng$^{2}$\thanks{Corresponding author.} and Tingzeng Wu$^{3}$\\
{\small $^{1}$School of Mathematical Sciences, } \\
{\small University of Electronic Science and Technology of China,} \\
{\small Chengdu, 611731, P.R. China}\\
{\small E-mail: lvhz@uestc.edu.cn}\\
{\small $^{2}$School of Mathematics and Information Science, North Minzu University, }\\
{\small Yinchuan, 750027, P.R. China} \\
{\small E-mail: dengkai04@126.com}\\
{\small $^{3}$School of Mathematics and Statistics, Qinghai Minzu University, }\\
{\small Xining, 810007, P.R. China} \\
{\small E-mail: mathtzwu@163.com}\\
}
\date{}

\begin{document}
\maketitle

\begin{abstract}
For a perfect matching $M$ of a graph $G$, a forcing set consists of edges of $M$ that determine $M$ uniquely, whereas an anti-forcing set consists of edges outside $M$ whose deletion makes $M$ unique. Taking the maximum (resp. minimum), over all perfect matchings of $G$, of the sizes of their smallest forcing and anti-forcing sets gives $F(G)$ and $\Af(G)$ (resp. $f(G)$ and $\af(G)$). The global forcing number $\gf(G)$ is the minimum size of an edge set that distinguishes all perfect matchings. The complete forcing number $\cf(G)$ is the minimum size of an edge set whose intersection with each perfect matching forces that matching. The decision problems $f(G)\le K$ and $\af(G)\le K$ are known to be NP-complete. Afshani et al.  asked about the complexity of computing $F(G)$. Zhang et al. included this question in their survey and posed the corresponding complexity questions for $\gf(G)$, $\cf(G)$, and $\Af(G)$. In this paper, we prove that the decision problems $\gf(G)\le K$ and $\cf(G)\le K$ are $\STwo$-complete even for connected matchable bipartite graphs of maximum degree at most five. We also show that the decision problems $F(G)\ge K$ and $\Af(G)\ge K$ are $\STwo$-complete even for connected matchable bipartite graphs of maximum degree at most three. We establish hardness for $\gf(G)$, $\cf(G)$ and $F(G)$ by reductions from the truth problem for quantified 3DNF formulas, and derive the result for $\Af(G)$ from that for $F(G)$ by subdividing every edge twice.
\end{abstract}


\section{Introduction}\label{sec:intro}

A perfect matching (or $1$-factor) of a simple graph $G=(V,E)$ is a set of pairwise disjoint edges covering all vertices of $G$. In chemical graph theory, perfect matchings of the carbon-skeleton graph of a benzenoid hydrocarbon represent its Kekul\'e structures, whose enumeration and structural properties have been studied extensively \cite{CyvinGutman1988,GutmanCyvin1989}. Klein and Randi\'c~\cite{KleinRandic1987} studied the innate degree of freedom of a Kekul\'e structure by asking how many double bonds must be specified to determine the entire structure. Harary et al. \cite{Harary1991} subsequently formulated this idea for perfect matchings of graphs under the name of the forcing number. The surveys of Che and Chen~\cite{CheChen2011} and Zhang et al. \cite{ZhangHeLiuZhang2025} describe the development of this subject and its connections with chemical graph theory.

For a graph $G$ with at least one perfect matching, let $\MM(G)$ denote its set of perfect matchings. Given $M\in\MM(G)$, a set $S\subseteq M$ is a forcing set of $M$ if $M$ is the only perfect matching containing $S$, and the minimum size of such a set is $f(G,M)$. Alternatively, one may delete edges outside $M$ so that $M$ becomes the unique perfect matching of the resulting graph. Li~\cite{Li1997} studied this operation for hexagonal systems through forcing single edges. Vuki\v{c}evi\'c and Trinajsti\'c~\cite{VukicevicTrinajstic2007,VukicevicTrinajstic2008} subsequently introduced the anti-forcing number of a graph as the minimum number of edges whose deletion leaves a unique perfect matching. Lei et al. \cite{LeiYehZhang2016} defined the anti-forcing number of a prescribed perfect matching and established a minimax theorem relating it to alternating cycles in plane bipartite graphs. Specifically, a set $A\subseteq E(G)\setminus M$ is an anti-forcing set of $M$ if $M$ is the unique perfect matching of $G-A$, and the minimum size of such a set is $\af(G,M)$. The minimum and maximum of $f(G,M)$ over $M\in\MM(G)$ are $f(G)$ and $F(G)$, respectively, and the corresponding extrema of $\af(G,M)$ are $\af(G)$ and $\Af(G)$. A related notion is that of a uniquely restricted matching, which is the unique perfect matching of the subgraph induced by its endpoints. Francis et al. \cite{FrancisJacobJana2018} studied algorithms for finding maximum uniquely restricted matchings in several graph classes, while F\"urst and Rautenbach~\cite{FurstRautenbach2021} established lower bounds on their maximum size in subcubic graphs of girth at least five.

To distinguish all perfect matchings of $G$ using a single edge set, Vuki\v{c}evi\'c and Sedlar~\cite{VukicevicSedlar2004} introduced the notion of global forcing. A set $S\subseteq E(G)$ is a global forcing set if $M\cap S\ne N\cap S$ for every pair of distinct perfect matchings $M,N\in\MM(G)$, and the minimum size of such a set is $\gf(G)$. Xu et al.~\cite{XuZhangCai2015} introduced complete forcing, which further requires $M\cap S$ to be a forcing set of $M$ for every $M\in\MM(G)$. The minimum size of a complete forcing set is $\cf(G)$.  Thus global forcing distinguishes the whole matching family, whereas complete forcing requires a forcing certificate within every member of that family.

Exact values and bounds for these parameters have been studied extensively. Pachter and Kim~\cite{PachterKim1998} established that the $2n\times2n$ square grid has minimum forcing number $n$ and maximum forcing number $n^2$, while Kleinerman~\cite{Kleinerman2006} determined the maximum forcing number for even rectangular and toroidal grids. For a hexagonal system $H$, Xu et al.~\cite{XuBianZhang2013} and Lei et al.~\cite{LeiYehZhang2016} characterized $F(H)$ and $\Af(H)$, respectively. Deng~\cite{Deng2007} gave an algorithm for computing $\af(H)$ on hexagonal chains, and Do\v{s}li\'c~\cite{Doslic2007} determined $\gf(H)$ for catacondensed hexagonal systems. Xu et al. \cite{XuZhangCai2015} obtained formulas for $\cf(H)$ on hexagonal chains, while Chan et al. \cite{ChanXuNong2015} gave a linear-time algorithm for catacondensed hexagonal systems. For further results, see the survey by Zhang et al.~\cite{ZhangHeLiuZhang2025} and the references therein.

Adams et al.~\cite{Adams2004} proved that deciding $f(G,M)\le K$ for a specified perfect matching $M$ is $\NP$-complete even on bipartite graphs of maximum degree three. Afshani et al.~\cite{Afshani2004} established $\NP$-completeness for $f(G)\le K$ on bipartite graphs and asked for the complexity of computing $F(G)$. Deng and Zhang~\cite{DengZhang2017} proved that deciding $\af(G,M)\le K$ is $\NP$-complete for bipartite graphs of maximum degree four. Aoshima et al.~\cite{AoshimaEtAl2026} recently showed that deciding $f(G)\le K$, $\af(G,M)\le K$, or $\af(G)\le K$ is $\NP$-complete even on bipartite graphs of maximum degree three. Their result for $\af(G)\le K$ resolves Problem 4.35 in the survey by Zhang et al.~\cite{ZhangHeLiuZhang2025}. The same idea arises in graph coloring, where Harary et al.~\cite{HararySlanyVerbitsky2007} proved that testing whether the forcing chromatic number is at most two is $\mathsf{coNP}$-hard.

The $\NP$-completeness results for perfect matchings mentioned above all concern the existence of a small forcing or anti-forcing set, either for a specified perfect matching or for some perfect matching of the graph. For the maximum parameters, $F(G)\ge K$ means that some perfect matching has no forcing set of fewer than $K$ edges, and $\Af(G)\ge K$ has the analogous meaning for anti-forcing sets. The inequalities $\gf(G)\le K$ and $\cf(G)\le K$ ask a different question: whether one edge set of at most $K$ edges distinguishes every pair of perfect matchings or has an intersection with each perfect matching that forces it, respectively. Thus the maximum problems rule out every small certificate for a chosen matching, whereas the global and complete problems require a chosen small edge set to satisfy a condition across all matchings. This distinction indicates that the four problems may have a different complexity classification from the $\NP$-complete problems discussed above.

In this paper, we determine the complexity of the decision problems associated with $\gf(G)$, $\cf(G)$, $F(G)$, and $\Af(G)$, corresponding to Problems 5.21, 6.39, 3.60, and 4.36, respectively, in the survey \cite{ZhangHeLiuZhang2025}. We denote these problems by $\GF$, $\CF$, $\MF$, and $\MAF$, define them formally in Section~\ref{sec:decision-problems}, and prove that each is $\STwo$-complete. Our main results are as follows:

\begin{theorem}\label{thm:main-global}
$\GF$ is $\STwo$-complete, even for connected matchable bipartite graphs of maximum degree at most five.
\end{theorem}

\begin{theorem}\label{thm:main-complete}
$\CF$ is $\STwo$-complete, even for connected matchable bipartite graphs of maximum degree at most five.
\end{theorem}

\begin{theorem}\label{thm:main-max}
$\MF$ is $\STwo$-complete, even for connected matchable bipartite graphs of maximum degree at most three.
\end{theorem}

\begin{theorem}\label{thm:main-antimax}
$\MAF$ is $\STwo$-complete, even for connected matchable bipartite graphs of maximum degree at most three.
\end{theorem}

The remainder of this paper is organized as follows. Section \ref{sec:prelim} introduces the four decision problems and establishes their membership in $\STwo$. Section \ref{sec:compilers} develops the edge-set transformations used in the global and complete forcing proofs, which appear in Sections \ref{sec:gf} and \ref{sec:cf}. Section \ref{sec:max-forcing} proves the maximum forcing result, including the reduction to maximum degree three. Section \ref{sec:max-antiforcing} derives the maximum anti-forcing result, and Section \ref{sec:conclusion} concludes the paper.

\section{Preliminaries}\label{sec:prelim}

\subsection{Matchings and conformal cycles}

In this paper, we consider only finite, simple, and undirected graphs. A graph is \emph{matchable} if it has a perfect matching. For a graph $G$, we denote by $\MM(G)$ its set of perfect matchings, by $\Delta(G)$ its maximum degree, and by $V(S)$ the set of endpoints of an edge subset $S \subseteq E(G)$. We allow the empty graph to have the empty perfect matching. A path of length $k$ with vertices $v_0, v_1, \dots, v_k$ in order is denoted by $\langle v_0, v_1, \dots, v_k \rangle$. A cycle is \emph{$M$-alternating} if its edges alternate between $M$ and $E(G)\setminus M$. An even cycle $C$ is \emph{conformal} (also known as \emph{nice}) if $G - V(C)$ has a perfect matching. The two perfect matchings of $C$ are referred to as its two \emph{frames}. Equivalently, an even cycle $C$ is conformal if and only if it is $M$-alternating with respect to some $M \in \MM(G)$. An edge $e = uv$ is called \emph{allowed} if it belongs to some perfect matching of $G$, a condition equivalent to $G - \{u, v\}$ admitting a perfect matching, which 
can be verified in polynomial time \citep{Edmonds1965}. For standard matching-theoretic terminology and notation not defined here, we refer the reader to Lov\'asz and Plummer~\citep{LovaszPlummer1986}.

\begin{lemma}[\cite{Adams2004, LeiYehZhang2016}]\label{lem:alternating}
Let $G$ be a matchable graph and $M \in \MM(G)$.
\begin{enumerate}[label=\textup{(\roman*)}]
\item A subset $S \subseteq M$ is a forcing set of $M$ if and only if $S$ intersects every $M$-alternating cycle of $G$.
\item A subset $A \subseteq E(G) \setminus M$ is an anti-forcing set of $M$ if and only if $A$ intersects every $M$-alternating cycle of $G$.
\end{enumerate}
\end{lemma}

Let $G = (W\cup B; E)$ be a bipartite graph admitting a perfect matching $M$. Following \cite{Adams2004,PachterKim1998}, we associate with $(G, M)$ an auxiliary directed graph $D(G, M)$ obtained by orienting each matching edge $e \in M$ from $B$ to $W$  and each nonmatching edge $e \in E(G) \setminus M$ from $W$ to $B$. Under this construction, directed 
cycles in $D(G, M)$ correspond bijectively to $M$-alternating cycles in $G$. Consequently, by 
Lemma \ref{lem:alternating}, a subset $S \subseteq M$ forces $M$ if and only if the vertex-deleted subdigraph $D(G, M) - V(S)$ is acyclic, and a subset $A \subseteq E(G) \setminus M$ anti-forces $M$ if and only if the arc-deleted subdigraph $D(G - A, M)$ is acyclic. Because directed acyclicity can be decided in linear time via depth-first search, verifying whether a candidate set forces or anti-forces a prescribed perfect matching is polynomial-time solvable.

\subsection{Forcing parameters and their projection properties}

For a matchable graph $G$ and a perfect matching $M \in \MM(G)$, the \emph{forcing number} $f(G, M)$ and the \emph{anti-forcing number} $\af(G, M)$ are defined by
\begin{align*}
f(G,M) &= \min\{|S| : S\subseteq M\text{ forces }M\},\\
\af(G,M) &= \min\{|A| : A\subseteq E(G)\setminus M\text{ anti-forces }M\}.
\end{align*}
Taking the minimum and maximum over $M\in\MM(G)$ yields four graph invariants:
\begin{align*}
f(G) &= \min_{M\in\MM(G)}f(G,M), & F(G) &= \max_{M\in\MM(G)}f(G,M),\\
\af(G) &= \min_{M\in\MM(G)}\af(G,M), & \Af(G) &= \max_{M\in\MM(G)}\af(G,M).
\end{align*}
An edge subset $S\subseteq E(G)$ is called \emph{global forcing} if the restriction map $M \mapsto M\cap S$ is injective on $\MM(G)$, and is called \emph{complete forcing} if $M\cap S$ forces $M$ for every $M\in\MM(G)$. The minimum cardinalities of such edge sets are the \emph{global forcing number} $\gf(G)$ and the \emph{complete forcing number} $\cf(G)$, respectively.

The following criteria provide equivalent characterizations of global and complete forcing sets via conformal cycles.

\begin{lemma}[\cite{CaiZhang2012,XuZhangCai2015}]\label{lem:signatures}
Let $G$ be a matchable graph and $S\subseteq E(G)$.
\begin{enumerate}[label=\textup{(\roman*)}]
\item $S$ is a global forcing set of $G$ if and only if $S$ intersects every conformal cycle of $G$.
\item $S$ is a complete forcing set of $G$ if and only if $S$ intersects both frames of every conformal cycle of $G$.
\end{enumerate}
\end{lemma}

In particular, Lemma~\ref{lem:signatures} immediately implies that $\gf(G) \le \cf(G)$ for every matchable graph $G$. 

\subsection{Decision problems and complexity preliminaries}\label{sec:decision-problems}

To study the computational complexity of $\gf(G)$, $\cf(G)$, $F(G)$, and $\Af(G)$, we consider the four decision problems in Table~\ref{tab:problems}. Each takes a matchable graph $G$ and a nonnegative integer $K$ as input.

\begin{table}[ht]
\centering
\begin{tabular}{llc}
\toprule
Problem & Question & Degree bound \\
\midrule
$\GF$  & Is $\gf(G)\leq K$? & $5$ \\
$\CF$  & Is $\cf(G)\leq K$? & $5$ \\
$\MF$  & Is $F(G)\geq K$?  & $3$ \\
$\MAF$ & Is $\Af(G)\geq K$? & $3$ \\
\bottomrule
\end{tabular}
\caption{The four decision problems and their maximum-degree bounds for $\STwo$-completeness on connected matchable bipartite graphs.}\label{tab:problems}
\end{table}

We adopt standard concepts from computational complexity theory \citep{Stockmeyer1976,AroraBarak2009}. The classes $\STwo$ and $\PTwo$ lie at the second level of the polynomial hierarchy. A language $L\subseteq\{0,1\}^*$ belongs to $\STwo$ if, for some polynomial $p$ and relation $R$ decidable in deterministic polynomial time, $x\in L$ holds exactly when $\exists y\in\{0,1\}^{p(|x|)}\ \forall z\in\{0,1\}^{p(|x|)}\ R(x,y,z)$. The class $\PTwo$ consists of the complements of languages in $\STwo$, equivalently those for which $x\in L$ holds exactly when $\forall y\in\{0,1\}^{p(|x|)}\ \exists z\in\{0,1\}^{p(|x|)}\ R(x,y,z)$ for some such $p$ and $R$. For either class, a decision problem is complete if it belongs to that class and every problem in the class reduces to it by a polynomial-time many-one reduction.

\begin{proposition}\label{prop:membership}
The four decision problems $\GF$, $\CF$, $\MF$ and $\MAF$ belong to $\STwo$.
\end{proposition}

\begin{proof}
By Lemma~\ref{lem:signatures}(i), $\gf(G)\le K$ holds if and only if some $S\subseteq E(G)$ with $|S|\le K$ satisfies $S\cap(M\triangle N)\ne\emptyset$ for every pair of distinct perfect matchings $M,N$. By Lemma~\ref{lem:signatures}(ii), the corresponding condition for $\cf(G)\le K$ is $S\cap(M\setminus N)\ne\emptyset$ for every ordered pair of distinct perfect matchings $M,N$. In both cases, $S$ is chosen existentially, while $M$ and $N$ are universally quantified edge subsets of $G$. The predicate checks $|S|\le K$ and requires the appropriate intersection whenever $M$ and $N$ are distinct perfect matchings. Since these checks take polynomial time, $\GF$ and $\CF$ belong to $\STwo$.

For $\MF$, existentially choose an edge subset $M\subseteq E(G)$ and universally quantify over edge subsets $S\subseteq E(G)$. The predicate requires $M$ to be a perfect matching and, whenever $S\subseteq M$ and $|S|<K$, requires that $S$ does not force $M$. For $\MAF$, it instead requires that every $S\subseteq E(G)\setminus M$ with $|S|<K$ fails to anti-force $M$. Recognizing a perfect matching can be done in polynomial time. Moreover, for a matchable graph $G$ and $M \in \mathcal{M}(G)$, a subset $S \subseteq M$ forces $M$ if and only if $(G - V(S)) - e$ has no perfect matching for every $e \in M \setminus S$, and a subset $A \subseteq E(G) \setminus M$ anti-forces $M$ if and only if $(G - A) - e$ has no perfect matching for every $e \in M$. Both conditions can be checked in polynomial time via Edmonds' matching algorithm~\cite{Edmonds1965}. Thus, these predicates give $\exists\forall$ characterizations of $\MF$ and $\MAF$, proving that both belong to $\STwo$.
\end{proof}

To establish $\STwo$-hardness, we reduce from the $\STwo$-complete truth problem $\mathcal{Q}$ for quantified formulas of the form $\exists X\,\forall Y\,\neg\Psi(X,Y)$, where $\Psi$ is a 3CNF formula~\citep{Stockmeyer1976}. An instance consists of $\Psi$ and a partition of its variables into $X$ and $Y$, with each clause containing exactly three literals on distinct variables. The problem asks whether
\begin{equation}\label{eq:source}
\exists \alpha \in \{0,1\}^{X}\ \forall \beta \in \{0,1\}^{Y}\quad \neg \Psi(\alpha, \beta).
\end{equation}
This is the standard existential-universal quantified Boolean formula evaluation where $\neg\Psi$ is in 3DNF. We assume that $\Psi$ has at least one clause and that $|X|\geq1$.

\section{Exact elimination of prescribed base sets}\label{sec:compilers}

For a matchable graph $G$ and a given edge set $B \subseteq E(G)$, we ask whether $B$ is a global forcing set and whether it is a complete forcing set. We determine the minimum number of additional edges needed to make $B$ a global forcing set and, separately, a complete forcing set. Formally, define
\begin{align*}
\gext_B(G)&=\min\{|T|:T\subseteq E(G)\setminus B,\ B\cup T\text{ is global forcing}\},\\
\cext_B(G)&=\min\{|T|:T\subseteq E(G)\setminus B,\ B\cup T\text{ is complete forcing}\}.
\end{align*}
If an edge $e\in B$ is not allowed, removing $e$ from $B$ does not change either $\gext_B(G)$ or $\cext_B(G)$. Since allowed edges can be identified in polynomial time, we henceforth assume that every edge in $B$ is allowed.

\subsection{The global forcing construction}

For each $e=uv\in B$, delete $uv$ and add four private vertices $a,b,c,d$ together with the edges $ub,ud,av,ab,ad,cv,cb$. Let $H_e$ be the subgraph consisting of $u,v,a,b,c,d$ and the seven edges just added, with $u$ and $v$ as its ports. After carrying out this replacement for every edge of $B$, denote the resulting graph by $G_B$ (see Fig.~\ref{fig:compilers}(a)). If $G$ is bipartite, choose the labels so that $u,a,c$ are white and $v,b,d$ are black. Set $C_e=\{ud,cv\}$.

\begin{figure}[ht]
\centering
\begin{minipage}[t]{0.48\textwidth}
\centering
\begin{tikzpicture}[scale=1.1,white vertex/.style={circle,draw,fill=white,inner sep=2.4pt},black vertex/.style={circle,draw,fill=black,inner sep=2.4pt}]
\coordinate (u) at (-1.6,0);\coordinate (a) at (0,0);\coordinate (c) at (0.9,1);
\coordinate (b) at (-0.7,1);\coordinate (d) at (-0.7,-1);\coordinate (v) at (1.6,0);
\draw (u)--(b)--(a)--(v) (a)--(d) (c)--(b);
\draw[blue!65!black,very thick] (u)--(d) (c)--(v);
\node[white vertex,label=left:$u$] at (u) {};\node[white vertex,label=below:$a$] at (a) {};\node[white vertex,label=above:$c$] at (c) {};
\node[black vertex,label=above:$b$] at (b) {};\node[black vertex,label=below:$d$] at (d) {};\node[black vertex,label=right:$v$] at (v) {};
\end{tikzpicture}

\small (a) Global forcing construction: $C_e=\{ud,cv\}$.
\end{minipage}\hfill
\begin{minipage}[t]{0.48\textwidth}
\centering
\begin{tikzpicture}[scale=1.1,white vertex/.style={circle,draw,fill=white,inner sep=2.4pt},black vertex/.style={circle,draw,fill=black,inner sep=2.4pt}]
\coordinate (u) at (-1,0.8);\coordinate (v) at (1,0.8);\coordinate (a) at (1,-0.8);\coordinate (b) at (-1,-0.8);
\draw (v)--(a)--(b);
\draw[blue!65!black,very thick] (u)--(v) (u)--(b);
\node[white vertex,label=left:$u$] at (u) {};\node[black vertex,label=right:$v$] at (v) {};
\node[white vertex,label=right:$a_e$] at (a) {};\node[black vertex,label=left:$b_e$] at (b) {};
\end{tikzpicture}

\small (b) Complete forcing construction: $A_e=\{uv,ub_e\}$.
\end{minipage}
\caption{The global and complete forcing constructions. White and black vertices indicate the bipartition, and blue edges indicate the specified pairs $C_e$ and $A_e$, respectively.
The global construction deletes $uv$, whereas the complete construction retains it.}\label{fig:compilers}
\end{figure}

\begin{lemma}\label{lem:gf-states} 
Let $N$ be a perfect matching of $G_B$. For each $e\in B$, the restriction $N\cap E(H_e)$ is one of the four local matchings listed in Table \ref{tab:gf-block}. Keeping the edges $N\cap(E(G)\setminus B)$ and adding each $e\in B$ for which $N$ uses state $1$, $2$, or $3$ in $H_e$ yields a perfect matching of $G$. Conversely, for any $M\in\MM(G)$, keeping the edges of $M\setminus B$, using state $0$ in $H_e$ for each $e\in B\setminus M$, and independently choosing one of states $1$, $2$, or $3$ in $H_e$ for each $e\in M\cap B$ yields a perfect matching of $G_B$.
\end{lemma}

\begin{table}[ht]
\centering
\caption{The four local matching states of $H_e$.}
\label{tab:gf-block}
\begin{tabular}{lll}
\toprule
State & $N\cap E(H_e)$ & $N\cap C_e$\\
\midrule
$0$ & $\{ad,cb\}$    & $\emptyset$\\
$1$ & $\{ub,ad,cv\}$ & $\{cv\}$\\
$2$ & $\{ud,av,cb\}$ & $\{ud\}$\\
$3$ & $\{ud,ab,cv\}$ & $\{ud,cv\}$\\
\bottomrule
\end{tabular}
\end{table}

\begin{proof}
Fix $e=uv\in B$ and $N\in\MM(G_B)$. The four new vertices $a,b,c,d$ have no neighbors outside $H_e$, so they must all be matched within $H_e$. Since the edges of $N$ in $H_e$ cover an even number of vertices, either neither or both of the ports $u,v$ are matched within $H_e$. If neither port is matched within $H_e$, the edges $ad$ and $cb$ are forced, giving state $0$. If both ports are matched within $H_e$, then $c$ is matched to either $v$ or $b$. In the first case, matching $d$ to $a$ or to $u$ gives states $1$ and $3$, respectively. In the second case, $av$ and $ud$ are forced, giving state $2$. In $G$, select every edge of $N$ in $E(G)\setminus B$, and select $e\in B$ whenever $N$ uses state $1$, $2$, or $3$ in $H_e$. For any $x\in V(G)$, let $f$ be the unique edge of $N$ incident with $x$. If $f\in E(G)\setminus B$, then $f$ is selected and every block having $x$ as a port is in state $0$. Otherwise, $f$ lies in a block $H_e$ that has $x$ as a port and is therefore in a nonzero state, so the corresponding original edge $e$ is selected. Since $N$ matches $x$ within $H_e$, every other block having $x$ as a port must be in state $0$. Hence exactly one selected edge meets $x$, and the selected edges form a perfect matching of $G$.

Conversely, combine $M\setminus B$ with state $0$ in $H_e$ for each $e\in B\setminus M$ and a nonzero state in $H_e$ for each $e\in M\cap B$. By Table \ref{tab:gf-block}, these edges form a perfect matching of $G_B$, and the nonzero states can be chosen independently because all three match the same two ports.
\end{proof}

\begin{theorem}\label{thm:gf-compiler}
The global forcing number of $G_B$ is $2|B|+\gext_B(G)$. Moreover, every global forcing set $S$ of $G_B$ can be replaced without increasing its size by $R\cup\bigcup_{e\in B}C_e$, where $R=S\cap(E(G)\setminus B)$ and $B\cup R$ is a global forcing set in $G$.
\end{theorem}

\begin{proof}
Let $S$ be a global forcing set of $G_B$, and put $R=S\cap(E(G)\setminus B)$. Fix $e\in B$ and choose a perfect matching $M$ of $G$ containing $e$. Fix the state of each block other than $H_e$, and form three perfect matchings by using states $1$, $2$, and $3$ in $H_e$. By Lemma \ref{lem:gf-states}, this gives three perfect matchings of $G_B$ that coincide outside $H_e$. Since $S$ is global forcing, $S \cap E(H_e)$ must pairwise distinguish these three matchings. Because a single edge yields only two possible intersections with a perfect matching, it follows that $|S \cap E(H_e)| \ge 2$. Since the edge sets of distinct $H_e$ are pairwise disjoint, we obtain $|S| \ge 2|B| + |R|$.

Suppose on the contrary that $B \cup R$ is not  a global forcing set in $G$. Then there exist two distinct perfect matchings $M_1, M_2$ of $G$ that coincide on $B \cup R$. In particular, $M_1 \cap B = M_2 \cap B$, and hence $M_1 \setminus B \ne M_2 \setminus B$. For each $e \in B$, we assign state~$1$ to $H_e$ in both constructions if $e \in M_1 \cap M_2$, and state~$0$ otherwise. By Lemma \ref{lem:gf-states}, combining $M_1\setminus B$ and $M_2\setminus B$, respectively, with the edges specified by the chosen state in each $H_e$ produces two perfect matchings $\widetilde M_1$ and $\widetilde M_2$ of $G_B$. Since $M_1 \setminus B \ne M_2 \setminus B$, we have $\widetilde{M}_1 \ne \widetilde{M}_2$. However, $\widetilde{M}_1$ and $\widetilde{M}_2$ coincide on every $H_e$ as well as on $R$ (since $M_1$ and $M_2$ coincide on $R$). Since $E(G_B)=(E(G)\setminus B)\cup\bigcup_{e\in B}E(H_e)$ and $R=S\cap(E(G)\setminus B)$, we have $S=R\cup\bigcup_{e\in B}(S\cap E(H_e))$. It follows that $\widetilde{M}_1 \cap S = \widetilde{M}_2 \cap S$, contradicting that $S$ is global forcing in $G_B$. Thus, $B \cup R$ is global forcing in $G$.

Conversely, let $U\subseteq E(G)\setminus B$ be such that $B\cup U$ is global forcing in $G$, and set $S'=U\cup\bigcup_{e\in B}C_e$. To show that $S'$ is a global forcing set of $G_B$, suppose that two perfect matchings $\widetilde{M}_1, \widetilde{M}_2$ of $G_B$ coincide on $S'$. In particular, they coincide on $C_e$ for every $e\in B$, which, together with the four distinct intersections in Table \ref{tab:gf-block}, implies that $\widetilde{M}_1$ and $\widetilde{M}_2$ use the same state in every $H_e$. Let $M_1, M_2$ be the corresponding perfect matchings of $G$ given by Lemma \ref{lem:gf-states}. Since $\widetilde{M}_1$ and $\widetilde{M}_2$ use the same state in each $H_e$ and also coincide on $U$, it follows that $M_1$ and $M_2$ coincide on $B\cup U$. Because $B\cup U$ is global forcing in $G$, we have $M_1 = M_2$, and hence $\widetilde{M}_1 = \widetilde{M}_2$. Thus $S'$ is global forcing in $G_B$ with $|S'|=2|B|+|U|$.

In particular, setting $U = R$ shows that $S' = R \cup \bigcup_{e \in B} C_e$ is a global forcing set of $G_B$ with $|S'| \le |S|$, so $S$ can be replaced by $S'$ without increasing its size. Furthermore, choosing $U \subseteq E(G) \setminus B$ of minimum size $|U| = \gext_B(G)$ such that $B \cup U$ is a global forcing set of $G$ gives $\gf(G_B) \le 2|B| + \gext_B(G)$, which, combined with the lower bound $|S| \ge 2|B| + |R| \ge 2|B| + \gext_B(G)$, yields $\gf(G_B) = 2|B| + \gext_B(G)$.
\end{proof}

\subsection{The complete forcing construction}

Given a graph $G$ and an edge subset $B \subseteq E(G)$, we construct the graph $\widehat{G}_B$ from $G$ by attaching a path $\langle u, b_e, a_e, v \rangle$ of length three between the endpoints of each edge $e = uv \in B$, such that the internal vertices $\{a_e, b_e\}$ are pairwise disjoint (see Fig. \ref{fig:compilers}(b)). Furthermore, set $A_e = \{uv, ub_e\}$ for each $e = uv \in B$, and let $F_0 = \{a_eb_e : e \in B\}$. 

We first show that the edges of $G$ in any complete forcing set of $\widehat G_B$ form a complete forcing set of $G$.

\begin{lemma}\label{lem:cf-lift}
For every $M\in\MM(G)$, the set $\rho(M)=M\cup F_0$ is a perfect matching of $\widehat G_B$. Moreover, for all $M,N\in\MM(G)$, we have $\rho(M)\setminus\rho(N)=M\setminus N$. Consequently, if $S$ is a complete forcing set of $\widehat G_B$, then $S\cap E(G)$ is a complete forcing set of $G$.
\end{lemma}

\begin{proof}
Since $F_0 = \{a_eb_e : e \in B\}$ matches all newly added vertices $\{a_e, b_e : e \in B\}$ and is disjoint from $E(G)$, $\rho(M) = M \cup F_0$ is a perfect matching of $\widehat G_B$ for every $M \in \MM(G)$. Moreover, for any $M, N \in \MM(G)$, because $M, N \subseteq E(G)$ and $E(G) \cap F_0 = \emptyset$, it follows that
\[
\rho(M) \setminus \rho(N) = (M \cup F_0) \setminus (N \cup F_0) = M \setminus N.
\]
Now assume that $S$ is a complete forcing set of $\widehat G_B$, and let $(M, N)$ be an ordered pair of distinct perfect matchings of $G$. Then $\rho(M)$ and $\rho(N)$ are distinct perfect matchings of $\widehat G_B$. Since $S$ is a complete forcing set of $\widehat G_B$, there exists an edge $f \in S \cap (\rho(M) \setminus \rho(N))$. By the preceding identity, we have $f \in S \cap (M \setminus N) \subseteq (S \cap E(G)) \cap (M \setminus N)$. Therefore, $S \cap E(G)$ is a complete forcing set of $G$.
\end{proof}

The following theorem is the complete forcing analogue of Theorem \ref{thm:gf-compiler}.

\begin{theorem}\label{thm:cf-compiler}
The complete forcing number of $\widehat G_B$ is $2|B|+\cext_B(G)$. Moreover, every complete forcing set $S$ of $\widehat G_B$ can be replaced without increasing its size by $T \cup \bigcup_{e \in B} A_e$, where $T = S \cap (E(G) \setminus B)$ and $B \cup T$ is a complete forcing set of $G$.
\end{theorem}
\begin{proof}
Let $S$ be a complete forcing set of $\widehat G_B$ and let $T = S \cap (E(G) \setminus B)$. For each edge $e = uv \in B$, since $e$ is allowed in $G$, there exists a perfect matching $M_e$ of $G$ containing $e$. Note that the $4$-cycle $C = \langle u, v, a_e, b_e, u \rangle$ is conformal in $\widehat G_B$, as $V(\widehat G_B) \setminus V(C)$ is perfectly matched by $(M_e \setminus \{e\}) \cup (F_0 \setminus \{a_e b_e\})$. Because a complete forcing set of $\widehat G_B$ must intersect both $\{uv, a_e b_e\}$ and $\{va_e, ub_e\}$ (each of which can be extended to a perfect matching of $\widehat G_B$), $S$ contains at least two edges from $E(C)$ for every $e \in B$. For the edges $e\in B$, the corresponding sets $S\cap E(C)$ are pairwise disjoint and lie in $S\setminus T$. Hence $|S|\ge 2|B|+|T|$. Moreover, by Lemma \ref{lem:cf-lift}, $S \cap E(G)$ is a complete forcing set of $G$. Since $S \cap E(G) =(S\cap B) \cup T \subseteq B \cup T$, it follows from the monotonicity of complete forcing sets that $B \cup T$ is also a complete forcing set of $G$.

Conversely, let $U \subseteq E(G) \setminus B$ be such that $B \cup U$ is a complete forcing set of $G$, and let $S' = U \cup \bigcup_{e \in B} A_e$. For each edge $e = uv \in B$, every perfect matching $\widetilde M$ of $\widehat G_B$ intersects the subgraph $Q_e = \langle u, v, a_e, b_e, u \rangle$ in exactly one of the three edge sets $\{a_eb_e\}$, $\{uv, a_eb_e\}$, or $\{ub_e, a_ev\}$. Observe that their intersections with $A_e = \{uv, ub_e\}$ are $\emptyset$, $\{uv\}$, and $\{ub_e\}$, respectively. Consequently, for any two perfect matchings $\widetilde M$ and $\widetilde N$ of $\widehat G_B$, we have $\widetilde M \cap A_e \neq \widetilde N \cap A_e$ whenever $\widetilde M \cap E(Q_e) \neq \widetilde N \cap E(Q_e)$. Moreover, replacing $\{uv, a_eb_e\}$ or $\{ub_e, a_ev\}$ by $e$, and deleting $\{a_eb_e\}$ for each $e \in B$, maps every perfect matching $\widetilde M$ of $\widehat G_B$ to a unique perfect matching $M$ of $G$ such that $M \setminus B = \widetilde M \setminus \bigcup_{e \in B} E(Q_e)$, and $e \in M$ if and only if $\widetilde M \cap A_e \neq \emptyset$.

To show that $S'$ is a complete forcing set of $\widehat G_B$, let $(\widetilde M, \widetilde N)$ be an ordered pair of distinct perfect matchings of $\widehat G_B$, and let $M, N \in \MM(G)$ be their corresponding perfect matchings of $G$. If $M \neq N$, then because $B \cup U$ is a complete forcing set of $G$, there exists an edge $f \in (B \cup U) \cap (M \setminus N)$. If $f \in U$, then $f \in U \cap (\widetilde M \setminus \widetilde N) \subseteq S' \cap (\widetilde M \setminus \widetilde N)$. If $f=e\in B$, then $e\in M\setminus N$. The matching $\widetilde M$ contains exactly one edge of $A_e=\{uv,ub_e\}$, whereas $\widetilde N$ contains neither. Since $A_e\subseteq S'$, that edge belongs to $S'\cap(\widetilde M\setminus\widetilde N)$. On the other hand, if $M = N$, then $\widetilde M$ and $\widetilde N$ coincide outside $\bigcup_{e \in B} E(Q_e)$, and since $\widetilde M \neq \widetilde N$, there exists some $e \in B$ with $\widetilde M \cap E(Q_e) \neq \widetilde N \cap E(Q_e)$. Since $M = N$, this implies $e \in M = N$ (otherwise both matchings would intersect $E(Q_e)$ in $\{a_e b_e\}$), so $\widetilde M \cap A_e$ and $\widetilde N \cap A_e$ are $\{uv\}$ and $\{ub_e\}$ in some order. Hence $(\widetilde M \cap A_e) \setminus (\widetilde N \cap A_e) \neq \emptyset$, and therefore $S' \cap (\widetilde M \setminus \widetilde N) \neq \emptyset$. Thus $S'$ is a complete forcing set of $\widehat G_B$ of size $|S'| = 2|B| + |U|$.

In particular, since $B \cup T$ is a complete forcing set of $G$, setting $U = T$ shows that $S' = T \cup \bigcup_{e \in B} A_e$ is a complete forcing set of $\widehat G_B$ with $|S'| = 2|B| + |T| \le |S|$, so $S$ can be replaced by $S'$ without increasing its size. Furthermore, choosing $U \subseteq E(G) \setminus B$ of minimum size $|U| = \cext_B(G)$ such that $B \cup U$ is a complete forcing set of $G$ gives $\cf(\widehat G_B) \le 2|B| + \cext_B(G)$, which, combined with the lower bound $|S| \ge 2|B| + |T| \ge 2|B| + \cext_B(G)$, yields $\cf(\widehat G_B) = 2|B| + \cext_B(G)$.
\end{proof}

The graphs $G_B$ and $\widehat G_B$ are simple, connected, and bipartite whenever $G$ has these properties, and both admit perfect matchings whenever $G$ does. In each graph, every original vertex $v \in V(G)$ has degree $\deg_G(v) + \deg_B(v)$, whereas every newly added vertex has degree at most~$3$ in $G_B$ and degree~$2$ in $\widehat G_B$. Consequently, if $G$ has maximum degree at most~$3$ and each vertex is incident with at most two edges of $B$, then both $G_B$ and $\widehat G_B$ have maximum degree at most~$5$, which will allow us to establish our $\STwo$-hardness results for bipartite graphs of maximum degree~$5$ in the following two sections. From a forcing perspective, the two constructions play distinct roles, as global forcing only requires distinguishing unordered pairs of perfect matchings, whereas complete forcing requires distinguishing every ordered pair $(M, N)$ via an edge in $M \setminus N$.

\section{Global forcing hardness}\label{sec:gf}

Let $\Psi(X,Y)$ have existential variables $X=\{x_1,\ldots,x_p\}$, universal variables $Y=\{y_{p+1},\ldots,y_n\}$, and clauses $D_1,\ldots,D_m$. Choose an arbitrary ordering of the three literals in each clause. For each $i\in\{1,\ldots,n\}$, construct a variable module with white vertices $u_i,v_i,g_i$ and a black vertex $z_i$. Join $u_i$ and $v_i$ by two internally disjoint paths
\begin{equation}\label{eq:ring-path}
P_i^s=u_i\,b_{i0}^s\,a_{i1}^s\,b_{i1}^s\,\cdots\,a_{im}^s\,b_{im}^s\,v_i,
\qquad s\in\{0,1\}.
\end{equation}
All internal vertices of these paths are distinct, with $a_{i\ell}^s$ white and $b_{i\ell}^s$ black. The two paths form the local cycle $Q_i=P_i^0\cup P_i^1$. Join consecutive variable modules into a ring by adding the \emph{ring connectors} $v_iz_i$ and $z_iu_{i+1}$ for $i=1,\ldots,n$, where $u_{n+1}=u_1$. Add the \emph{guard edges} $g_ib_{i0}^0$ and $g_ib_{i0}^1$ for every $i$, and the \emph{fallback edge} $g_iz_i$ only when $1 \le i \le p$. For each clause $D_\ell$, introduce a white vertex $c_\ell^W$ and a black vertex $c_\ell^B$. We represent the positive and negative literals of variable $i$ by $(i,1)$ and $(i,0)$, respectively. For each literal $(i,\tau)$ in $D_\ell$, add its two clause port edges $c_\ell^Wb_{i\ell}^{1-\tau}$ and $a_{i\ell}^{1-\tau}c_\ell^B$.

Let $\nu=(\nu_1,\ldots,\nu_n)\in\{0,1\}^n$ be an assignment to the variables of $\Psi$, where $\nu_i$ is the value of variable $i$. Starting at $u_1$, traverse $P_i^{\nu_i}$ from $u_i$ to $v_i$ and then the edges $v_iz_i,z_iu_{i+1}$, successively for $i=1,\ldots,n$. Since $u_{n+1}=u_1$, this gives a cycle $C_\nu$ through all variable modules. The clause port edges for a literal $(i,\tau)$ of $D_\ell$ attach to internal vertices of $P_i^{1-\tau}$. Since $C_\nu$ follows $P_i^{\nu_i}$ in module $i$, both attachment vertices lie outside $V(C_\nu)$ exactly when $\nu_i=\tau$.

\begin{figure}[htbp]
\centering
\resizebox{\linewidth}{!}{
\begin{tikzpicture}[white vertex/.style={circle,draw=black,fill=white,minimum size=6pt,inner sep=0pt},black vertex/.style={circle,draw=black,fill=black,minimum size=6pt,inner sep=0pt},base edge/.style={blue!65!black,densely dashed,line width=0.9pt},clear crossing/.style={preaction={draw=white,line width=3pt,solid}},every label/.style={font=\small,fill=white,inner sep=1pt},line width=0.6pt,line cap=round,line join=round]

\foreach \i/\x/\var in {1/0/x_1,2/5.4/y_2,3/10.8/y_3} {
  \node[white vertex,label={below left:$u_{\i}$}] (u\i) at (\x,0) {};
  \node[white vertex,label={below right:$v_{\i}$}] (v\i) at ({\x+4.2},0) {};
  \node[white vertex,label={left:$g_{\i}$}] (g\i) at ({\x+1},0) {};
  \node[black vertex,label={above:$z_{\i}$}] (z\i) at ({\x+4.8},0) {};
  \node[font=\small] at ({\x+2.1},1.85) {$\var$};
  \foreach \s/\y/\side in {1/0.85/above,0/-0.85/below} {
    \node[black vertex,label={\side:$b_{\i0}^{\s}$}] (b\i0\s) at ({\x+1},\y) {};
    \node[white vertex,label={\side:$a_{\i1}^{\s}$}] (a\i1\s) at ({\x+2.1},\y) {};
    \node[black vertex,label={\side:$b_{\i1}^{\s}$}] (b\i1\s) at ({\x+3.2},\y) {};
  }
}

\node[white vertex,label={below:$c_1^W$}] (cW) at (8.6,-2.4) {};
\node[black vertex,label={below:$c_1^B$}] (cB) at (7.5,-4) {};

\begin{scope}[on background layer]

\foreach \i in {1,2,3} {
  \foreach \s in {0,1} {
    \draw (u\i)--(b\i0\s)--(a\i1\s)--(b\i1\s)--(v\i);
  }
  \draw (g\i)--(b\i01);
  \draw[base edge] (g\i)--(b\i00);
  \draw (v\i)--(z\i);
}

\draw (z1)--(u2);
\draw (z2)--(u3);
\draw[rounded corners=8pt] (z3)--(16.2,0)--(16.2,2.25)--(-0.65,2.25)--(-0.65,0)--(u1);

\draw[base edge,clear crossing] (g1)..controls (2.4,0.55) and (4.1,0.55)..(z1);

\draw[clear crossing] (cW)..controls (6.7,-2.4) and (3.2,-2.1)..(b110);
\draw[clear crossing] (cB)..controls (3.4,-4) and (2.1,-2.4)..(a110);

\draw[base edge,clear crossing] (cW)..controls (9.35,-1.6) and (9.35,0.35)..(b211);
\draw[base edge,clear crossing] (cB)..controls (6.7,-2.1) and (6.7,0.15)..(a211);

\draw[base edge,clear crossing] (cW)..controls (10.5,-2.4) and (14,-2.1)..(b310);
\draw[base edge,clear crossing] (cB)..controls (11.6,-4) and (12.9,-2.4)..(a310);

\end{scope}
\end{tikzpicture}
}
\caption{The graph $L_\Psi$ for $\Psi=D_1=(x_1\vee\neg y_2\vee y_3)$ with $X=\{x_1\}$ and $Y=\{y_2,y_3\}$, where blue dashed edges indicate the edges of $B$ and white and black vertices indicate the bipartition.}\label{fig:gf-construction}
\end{figure}
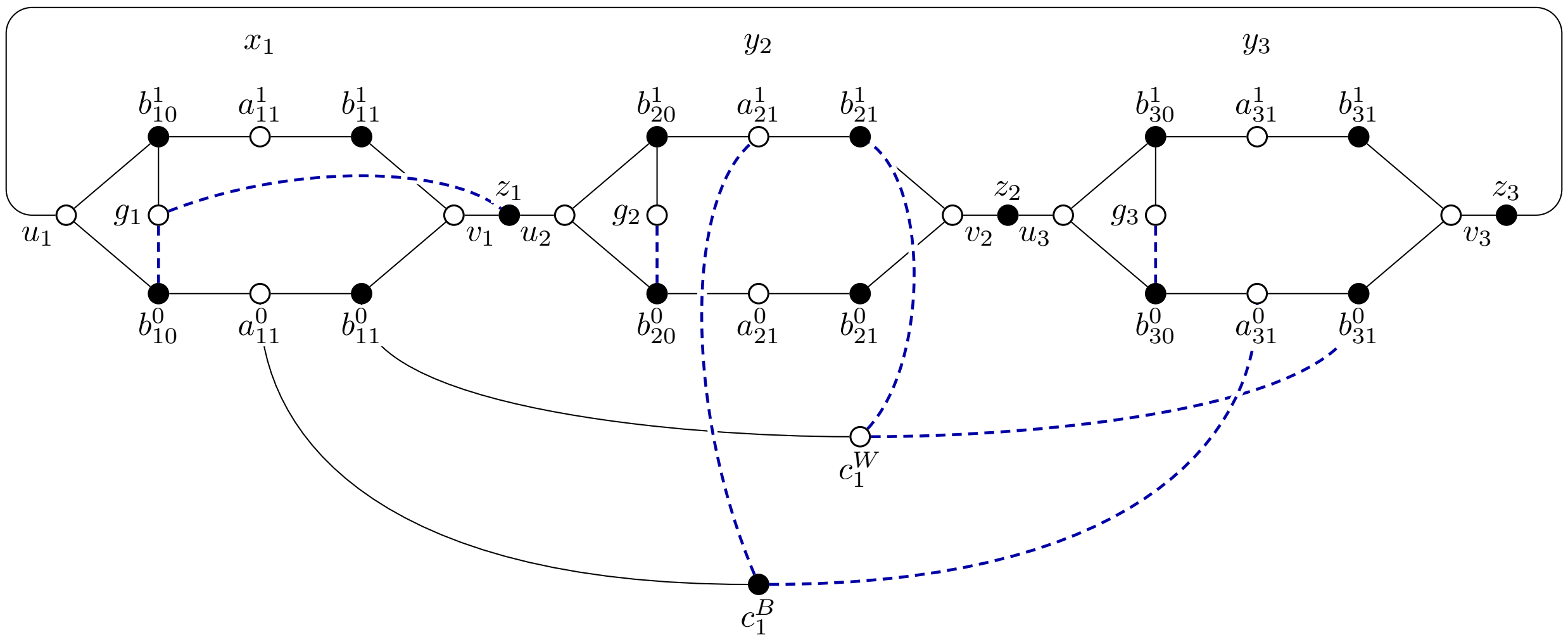

Let $B$ consist of the $n$ edges $g_ib_{i0}^0$, the $p$ fallback edges $g_iz_i$ for $1 \le i \le p$, and the four clause port edges associated with the second and third literals of each $D_\ell$. Hence $|B|=n+p+4m$. Denote the resulting graph by $L_\Psi$. The construction of $L_\Psi$ for $\Psi=D_1=(x_1\vee\neg y_2\vee y_3)$ with $X=\{x_1\}$ and $Y=\{y_2,y_3\}$ is illustrated in Fig. \ref{fig:gf-construction}.


\begin{lemma}\label{lem:gf-ring}
The graph $L_\Psi$ is connected, bipartite, and matchable, with $\Delta(L_\Psi)\le3$. Every vertex is incident with at most two edges of $B$, and every edge of $B$ is allowed. A cycle of $L_\Psi$ containing no edge of $B$ is conformal if and only if it is one of the following:
\begin{enumerate}[label=\textup{(\roman*)}]
\item $Q_i$ for some $1\le i\le p$;
\item $C_\nu$ for some assignment $\nu$ satisfying $\Psi$.
\end{enumerate}
\end{lemma}
\begin{proof}
The paths $P_i^0,P_i^1$ and the ring connector edges form a connected subgraph to which every guard and clause vertex is adjacent. Thus, $L_\Psi$ is connected. The specified vertex colors give a bipartition, and every vertex has degree at most three. The vertices incident with two edges of $B$ are precisely $g_i$ for $1\le i\le p$ and the clause vertices $c_\ell^W,c_\ell^B$ for $1\le\ell\le m$. To construct a perfect matching of $L_\Psi$, take $u_ib_{i0}^1$, $g_ib_{i0}^0$, and $v_iz_i$ for every $i$, together with $a_{i\ell}^sb_{i\ell}^s$ for every $i,\ell,s$. For each clause $D_\ell$, choose any one of its literals $(i,\tau)$ and replace $a_{i\ell}^{1-\tau}b_{i\ell}^{1-\tau}$ by
$c_\ell^Wb_{i\ell}^{1-\tau}$ and $a_{i\ell}^{1-\tau}c_\ell^B$.
These replacements give a perfect matching because different clauses have different indices $\ell$.

In $L_\Psi-B$, every $g_i$, $c_\ell^W$, and $c_\ell^B$ has degree one. Hence a cycle containing no edge of $B$ uses only variable paths and ring connectors. It is either $Q_i$, formed by both paths in one variable module, or $C_\nu$, formed by one path in each module and all the ring connectors.

If $p<i\le n$, then $g_i$ is isolated in $L_\Psi-V(Q_i)$, so $Q_i$ is not conformal. If $1\le i\le p$, match $g_i$ to $z_i$. For each $1\le j\le n$ with $j\ne i$, take $u_jb_{j0}^1$, $g_jb_{j0}^0$, $v_jz_j$, and all edges $a_{j\ell}^sb_{j\ell}^s$ with $1\le\ell\le m$ and $s\in\{0,1\}$. Since each clause contains literals on three distinct variables, it has a literal $(j,\tau)$ with $j\ne i$. For each clause $D_\ell$, choose such a literal and replace $a_{j\ell}^{1-\tau}b_{j\ell}^{1-\tau}$ by its two clause port edges. These replacements involve distinct indices $\ell$, so the resulting edges form a perfect matching of $L_\Psi-V(Q_i)$. Hence $Q_i$ is conformal.

Fix an assignment $\nu$. For each $1\le i\le n$, deleting $V(C_\nu)$ leaves $g_i$ and the internal vertices of $P_i^{1-\nu_i}$ in the $i$th variable module, all of which are covered by $g_ib_{i0}^{1-\nu_i}$ and the edges $a_{i\ell}^{1-\nu_i}b_{i\ell}^{1-\nu_i}$ for $1\le\ell\le m$. If $\nu$ satisfies $\Psi$, choose a true literal $(i,\tau)$ in each clause $D_\ell$. Since $\tau=\nu_i$, we replace $a_{i\ell}^{1-\nu_i}b_{i\ell}^{1-\nu_i}$ by the two clause port edges corresponding to $(i,\tau)$, thereby covering $c_\ell^W$ and $c_\ell^B$. The resulting edges form a perfect matching of $L_\Psi-V(C_\nu)$. Conversely, if some clause $D_\ell$ is false under $\nu$, every neighbor of $c_\ell^W$ belongs to $V(C_\nu)$. Hence $L_\Psi-V(C_\nu)$ has no perfect matching. Therefore $C_\nu$ is conformal exactly when $\nu$ satisfies $\Psi$.

Finally, the perfect matching used to show that $L_\Psi$ is matchable contains every edge $g_ib_{i0}^0$. Any clause port edge can also be included in such a perfect matching by choosing its associated literal. For $1\le i\le p$, the perfect matching of $L_\Psi-V(Q_i)$ constructed above contains $g_iz_i$ and extends to a perfect matching of $L_\Psi$ by adding a perfect matching of $Q_i$. Thus, every edge of $B$ is allowed.
\end{proof}

\begin{lemma}\label{lem:gf-gap}
For the graph $L_\Psi$ and edge set $B$ constructed above, $\gext_B(L_\Psi)=p$ if and only if there is an assignment $\alpha$ to $X$ such that $\Psi(\alpha,\beta)$ is false for every assignment $\beta$ to $Y$. If no such $\alpha$ exists, then $\gext_B(L_\Psi)=p+1$.
\end{lemma}
\begin{proof}
By Lemma \ref{lem:signatures}, an edge set is global forcing if and only if it meets every conformal cycle. The cycles $Q_i$ for $1\le i\le p$ are pairwise edge-disjoint, and Lemma \ref{lem:gf-ring} shows that they are conformal and contain no edge of $B$. Consequently, every extension of $B$ to a global forcing set contains at least one edge from each $Q_i$, and $\gext_B(L_\Psi)\ge p$.

For an assignment $\alpha$ to $X$, consider the edge set $T_\alpha=\{u_ib_{i0}^{1-\alpha_i}:1\le i\le p\}$, which intersects every cycle $Q_i$ for $1\le i\le p$. By Lemmas \ref{lem:signatures} and \ref{lem:gf-ring}, $B\cup T_\alpha$ is a global forcing set of $L_\Psi$ if and only if it intersects every conformal cycle of the form $C_\nu$. Since $C_\nu$ traverses $P_i^{\nu_i}$ in each variable module and contains no edge of $B$, it contains no edge of $B\cup T_\alpha$ if and only if $\nu|_X=\alpha$. Such a cycle is conformal exactly when $\Psi(\alpha,\nu|_Y)$ is true. Consequently, $B\cup T_\alpha$ is a global forcing set of $L_\Psi$ if and only if $\Psi(\alpha,\beta)$ is false for every assignment $\beta$ to $Y$.

Conversely, suppose $T\subseteq E(L_\Psi)\setminus B$, $|T|=p$, and $B\cup T$ is a global forcing set of $L_\Psi$. The lower-bound argument shows that $T$ contains exactly one edge from each $Q_i$ for $1\le i\le p$ and no other edges. For each $1\le i\le p$, define $\alpha_i\in\{0,1\}$ so that the edge of $T$ in $Q_i$ belongs to $P_i^{1-\alpha_i}$. For every assignment $\nu$ with $\nu|_X=\alpha$, the cycle $C_\nu$ contains no edge of $B\cup T$. Since $B\cup T$ is global forcing, Lemma \ref{lem:signatures} implies that no such cycle is conformal. Hence $\Psi(\alpha,\beta)$ is false for every assignment $\beta$ to $Y$ by Lemma \ref{lem:gf-ring}.

Finally, the ring connector $v_1z_1$ belongs to every $C_\nu$. Thus $B\cup T_\alpha\cup\{v_1z_1\}$ is a global forcing set of $L_\Psi$ for any assignment $\alpha$ to $X$, giving $\gext_B(L_\Psi)\le p+1$. Together with the lower bound and the equivalence proved above, this establishes the claimed values.
\end{proof}

\begin{proof}[Proof of Theorem~\ref{thm:main-global}]
Construct $G_B$ from $L_\Psi$ by replacing each edge $e\in B$ with the block $H_e$ defined in Section \ref{sec:compilers}, and set $K=2|B|+p$. By Theorem \ref{thm:gf-compiler} and Lemma \ref{lem:gf-gap}, $\gf(G_B)=K$ if $\Psi(X,Y)$ is a yes-instance of $\mathcal Q$, and $\gf(G_B)=K+1$ otherwise. Thus $\gf(G_B)\le K$ exactly when the source instance is a yes-instance. 

The construction can be carried out in polynomial time and produces a connected bipartite graph $G_B$ that admits a perfect matching by Lemma \ref{lem:gf-states}. Since every vertex of $L_\Psi$ has degree at most three and is incident with at most two edges of $B$, each original vertex has degree at most five after the replacement, while every new vertex has degree at most three. Thus the reduction proves $\STwo$-hardness under the stated restrictions, and the membership result in Proposition \ref{prop:membership} establishes $\STwo$-completeness.
\end{proof}

\section{Complete forcing hardness}\label{sec:cf}

We construct a new graph $H_\Psi$ for complete forcing from the graph $L_\Psi$ in Section \ref{sec:gf}. Put $r=m+1$. Delete the edges $g_iz_i$ for $1\le i\le p$. For every variable $i$ and $s\in\{0,1\}$, delete $b_{im}^sv_i$, introduce a white vertex $a_{ir}^s$ and a black vertex $b_{ir}^s$, and add the edges $b_{im}^sa_{ir}^s$, $a_{ir}^sb_{ir}^s$, and $b_{ir}^sv_i$. The clause port edges retain their endpoints at indices $1,\ldots,m$. Write $A_i^s=a_{ir}^s$, $B_i^s=b_{ir}^s$, $d_i^s=A_i^sB_i^s$, and $\ell_i^s=B_i^sv_i$. For each $1\le i\le p$, add the edges $f_i^0=A_i^0B_i^1$ and $f_i^1=A_i^1B_i^0$. The four edges $d_i^0,d_i^1,f_i^0,f_i^1$ form a $4$-cycle with frames $U_i=\{d_i^0,d_i^1\}$ and $J_i=\{f_i^0,f_i^1\}$. Denote the resulting graph by $R_\Psi$. In $R_\Psi$, the path $P_i^s$ is obtained from the corresponding path in $L_\Psi$ by replacing its last edge $b_{im}^sv_i$ with $\langle b_{im}^s,A_i^s,B_i^s,v_i\rangle$.

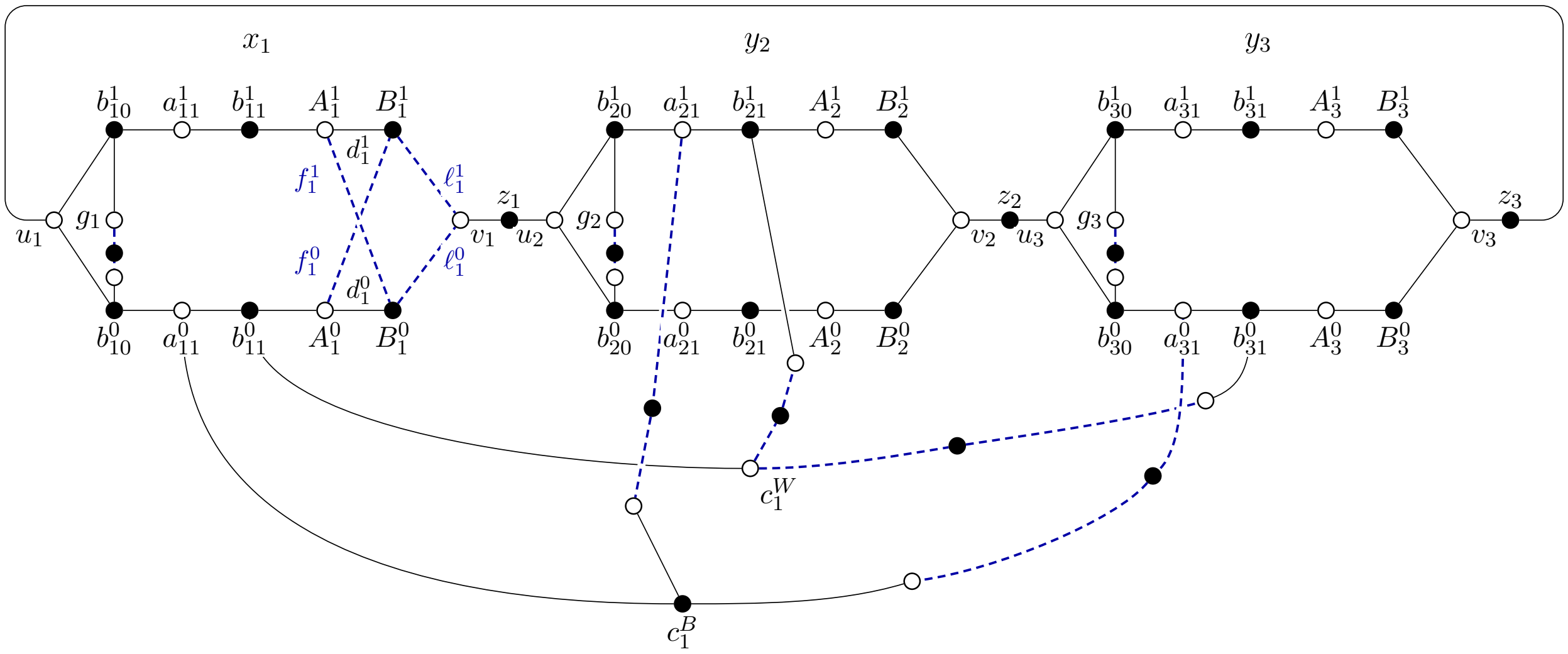
\begin{figure}[htbp]
\centering
\resizebox{\linewidth}{!}{
\begin{tikzpicture}[white vertex/.style={circle,draw=black,fill=white,minimum size=6pt,inner sep=0pt},black vertex/.style={circle,draw=black,fill=black,minimum size=6pt,inner sep=0pt},base edge/.style={blue!65!black,densely dashed,line width=0.9pt},clear crossing/.style={preaction={draw=white,line width=3pt,solid}},every label/.style={font=\normalsize,fill=white,inner sep=1pt},line width=0.6pt,line cap=round,line join=round]

\foreach \i/\x/\var in {1/0/x_1,2/6.65/y_2,3/13.3/y_3} {
  \node[white vertex,label={below left:$u_{\i}$}] (u\i) at (\x,0) {};
  \node[white vertex,label={below right:$v_{\i}$}] (v\i) at ({\x+5.4},0) {};
  \node[white vertex,label={left:$g_{\i}$}] (g\i) at ({\x+0.8},0) {};
  \node[black vertex,label={above:$z_{\i}$}] (z\i) at ({\x+6.05},0) {};
  \node[font=\large] at ({\x+2.7},2.35) {$\var$};
  \foreach \s/\y/\side in {1/1.2/above,0/-1.2/below} {
    \node[black vertex,label={\side:$b_{\i0}^{\s}$}] (b\i0\s) at ({\x+0.8},\y) {};
    \node[white vertex,label={\side:$a_{\i1}^{\s}$}] (a\i1\s) at ({\x+1.7},\y) {};
    \node[black vertex,label={\side:$b_{\i1}^{\s}$}] (b\i1\s) at ({\x+2.6},\y) {};
    \node[white vertex,label={\side:$A_{\i}^{\s}$}] (A\i\s) at ({\x+3.6},\y) {};
    \node[black vertex,label={\side:$B_{\i}^{\s}$}] (B\i\s) at ({\x+4.5},\y) {};
  }
  \path (g\i)--(b\i00) coordinate[pos=0.333333] (gx\i) coordinate[pos=0.666667] (gy\i);
  \node[black vertex] at (gx\i) {};
  \node[white vertex] at (gy\i) {};
}

\node[white vertex,label={below right:$c_1^W$}] (cW) at (9.25,-3.3) {};
\node[black vertex,label={below:$c_1^B$}] (cB) at (8.35,-5.1) {};

\node[black vertex] (Wx2) at (9.65,-2.6) {};
\node[white vertex] (Wy2) at (9.85,-1.9) {};
\node[black vertex] (Bx2) at (7.95,-2.5) {};
\node[white vertex] (By2) at (7.70,-3.8) {};
\node[black vertex] (Wx3) at (12,-3) {};
\node[white vertex] (Wy3) at (15.3,-2.4) {};
\node[black vertex] (Bx3) at (14.6,-3.4) {};
\node[white vertex] (By3) at (11.4,-4.8) {};

\begin{scope}[on background layer]

\foreach \i in {1,2,3} {
  \foreach \s in {0,1} {
    \draw (u\i)--(b\i0\s)--(a\i1\s)--(b\i1\s)--(A\i\s)--(B\i\s);
  }
  \draw (g\i)--(b\i01);
  \draw[base edge] (g\i)--(gx\i)--(gy\i);
  \draw (gy\i)--(b\i00);
  \draw (v\i)--(z\i);
}

\foreach \s in {0,1} {
  \draw[base edge] (B1\s)--(v1);
  \draw (B2\s)--(v2);
  \draw (B3\s)--(v3);
}

\draw[base edge,clear crossing] (A10)--(B11);
\draw[base edge,clear crossing] (A11)--(B10);

\draw (z1)--(u2);
\draw (z2)--(u3);
\draw[rounded corners=8pt] (z3)--(20.05,0)--(20.05,2.85)--(-0.65,2.85)--(-0.65,0)--(u1);

\draw[clear crossing] (cW)..controls (6.8,-3.3) and (2.6,-2.8)..(b110);
\draw[clear crossing] (a110)..controls (1.7,-4) and (4.4,-5.1)..(cB);

\draw[base edge,clear crossing] (cW)--(Wx2)--(Wy2);
\draw[clear crossing] (Wy2)--(b211);
\draw[base edge,clear crossing] (a211)--(Bx2)--(By2);
\draw[clear crossing] (By2)--(cB);

\draw[base edge,clear crossing] (cW)..controls (10.2,-3.3) and (11.1,-3.15)..(Wx3)..controls (13,-2.85) and (14.4,-2.65)..(Wy3);
\draw[clear crossing] (Wy3)..controls (15.8,-2.2) and (15.9,-1.9)..(b310);
\draw[base edge,clear crossing] (a310)..controls (15,-2.2) and (15,-3)..(Bx3)..controls (14.1,-4) and (12.5,-4.65)..(By3);
\draw[clear crossing] (By3)..controls (10.4,-5.1) and (9.3,-5.1)..(cB);

\end{scope}
\path (A10)--node[midway,above=1pt,font=\small,fill=white,inner sep=1pt] {$d_1^0$} (B10);
\path (A11)--node[midway,below=1pt,font=\small,fill=white,inner sep=1pt] {$d_1^1$} (B11);
\path (A10)--node[pos=0.25,left=7pt,font=\small,text=blue!65!black,fill=white,inner sep=1pt] {$f_1^0$} (B11);
\path (A11)--node[pos=0.25,left=7pt,font=\small,text=blue!65!black,fill=white,inner sep=1pt] {$f_1^1$} (B10);
\path (B10)--node[pos=0.55,right=4pt,font=\small,text=blue!65!black,fill=white,inner sep=1pt] {$\ell_1^0$} (v1);
\path (B11)--node[pos=0.55,right=4pt,font=\small,text=blue!65!black,fill=white,inner sep=1pt] {$\ell_1^1$} (v1);
\end{tikzpicture}}
\caption{The graph $H_\Psi$ for $\Psi=D_1=(x_1\vee\neg y_2\vee y_3)$ with $X=\{x_1\}$ and $Y=\{y_2,y_3\}$, where blue dashed edges indicate $B^c$ and white and black vertices indicate the bipartition.}\label{fig:cf-construction}
\end{figure}

Let $Z\subseteq E(R_\Psi)$ consist of the edges $g_ib_{i0}^0$ for all variables $i$ and the four clause port edges associated with the second and third literals of each clause. Thus $|Z|=n+4m$. For each $e=wb\in Z$, where $w$ is white and $b$ is black, delete $e$, introduce a black vertex $x_e$ and a white vertex $y_e$, and add $wx_e$, $x_ey_e$, and $y_eb$. Replacing every edge of $Z$ in this way yields $H_\Psi$. The construction of $H_\Psi$ for $\Psi=D_1=(x_1\vee\neg y_2\vee y_3)$ with $X=\{x_1\}$ and $Y=\{y_2,y_3\}$ is illustrated in Fig. \ref{fig:cf-construction}. Let $Z^*=\{wx_e,x_ey_e:e=wb\in Z\}$. Define $B^c\subseteq E(H_\Psi)$ by $B^c=Z^*\cup\{f_i^0,f_i^1,\ell_i^0,\ell_i^1:1\leq i\leq p\}$. Every vertex of $H_\Psi$ has degree at most three and is incident with at most two edges of $B^c$.


\begin{lemma}\label{lem:odd-subdivision}
The edge replacements defining $H_\Psi$ give a bijection between the cycles of $R_\Psi$ and those of $H_\Psi$. A cycle of $R_\Psi$ is conformal if and only if its corresponding cycle in $H_\Psi$ is conformal. If a cycle of $H_\Psi$ contains the path $\langle w,x_e,y_e,b\rangle$ for some $e=wb\in Z$, each of its two frames contains an edge of $B^c$.
\end{lemma}

\begin{proof}
Clearly, the vertices $x_e$ and $y_e$ have degree two. Therefore, any cycle of $H_\Psi$ containing an edge of the path $\langle w,x_e,y_e,b\rangle$ contains the entire path. Replacing every such path on a cycle by $e$ gives the inverse correspondence.

Let $C_0$ be a cycle of $R_\Psi$, and let $C$ be its corresponding cycle in $H_\Psi$. Suppose that $M_0$ is a perfect matching of $R_\Psi-V(C_0)$. Retain the edges of $M_0\setminus Z$. For each $e=wb\in Z\setminus E(C_0)$, use $wx_e$ and $y_eb$ if $e\in M_0$, and use $x_ey_e$ otherwise. If $e\in Z\cap E(C_0)$, its replacement path belongs to $C$ and contributes no vertices to $H_\Psi-V(C)$. Since $M_0$ matches every vertex of $R_\Psi-V(C_0)$ exactly once, the selected edges also match every vertex of $H_\Psi-V(C)$ exactly once. Conversely, let $M$ be a perfect matching of $H_\Psi-V(C)$. On each replacement path not contained in $C$, either $M$ contains $x_ey_e$, or it contains both $wx_e$ and $y_eb$. Discard $x_ey_e$ in the first case and replace the two end edges by $e$ in the second. The resulting edges form a perfect matching of $R_\Psi-V(C_0)$.

Finally, if $C$ contains the path $\langle w,x_e,y_e,b\rangle$, its consecutive edges $wx_e$ and $x_ey_e$, which lie in opposite frames of $C$, both belong to $B^c$. Hence each frame of $C$ meets $B^c$.
\end{proof}

\begin{lemma}\label{lem:cf-square}
For each $1\le i\le p$, the $4$-cycle with frames $U_i$ and $J_i$ is conformal in $H_\Psi$. If $T\subseteq E(H_\Psi)\setminus B^c$ and $B^c\cup T$ is a complete forcing set, then $|T|\ge p$. If $|T|=p$, then $T$ contains exactly one edge of $U_i$ for each $1\le i\le p$.
\end{lemma}

\begin{proof}
Construct a perfect matching of $R_\Psi$ by taking $u_jb_{j0}^1$, $g_jb_{j0}^0$, and $v_jz_j$ for every variable $j$, together with $a_{j\ell}^sb_{j\ell}^s$ for $1\le\ell\le r$ and $s\in\{0,1\}$. For each clause $D_\ell$, choose one of its literals $(j,\tau)$ and replace $a_{j\ell}^{1-\tau}b_{j\ell}^{1-\tau}$ by its two clause port edges. The replacements at different clauses involve different indices $\ell$, so the resulting edges form a perfect matching $M$ of $R_\Psi$.

Fix $1\le i\le p$. Since the clause port edges occur only at indices $1,\ldots,m$, both edges of $U_i$ belong to $M$, and their endpoints are precisely the four vertices of the cycle with frames $U_i$ and $J_i$. Hence $M\setminus U_i$ is a perfect matching of $R_\Psi-\{A_i^0,A_i^1,B_i^0,B_i^1\}$. This 4-cycle is therefore conformal in $R_\Psi$ and, by Lemma \ref{lem:odd-subdivision}, also in $H_\Psi$.

By Lemma \ref{lem:signatures}, a complete forcing set must meet both frames of this cycle. We have $J_i\subseteq B^c$ and $U_i\cap B^c=\emptyset$, so $T$ must contain at least one edge of $U_i$ for every $i$. Since the sets $U_i$ are pairwise disjoint, $|T|\ge p$. If equality holds, $T$ contains exactly one edge of each $U_i$.
\end{proof}

\begin{lemma}\label{lem:cf-cycles}
For an assignment $\alpha$ to $X$, let $T_\alpha=\{d_i^{1-\alpha_i}:1\le i\le p\}$. Then $B^c\cup T_\alpha$ is a complete forcing set of $H_\Psi$ if and only if $\Psi(\alpha,\beta)$ is false for every assignment $\beta$ to $Y$.
\end{lemma}
\begin{proof}
Fix an assignment $\alpha$ to $X$ and set $S=B^c\cup T_\alpha$. Let $C$ be a cycle of $H_\Psi$ and $C_0$ its corresponding cycle in $R_\Psi$. If $C_0$ contains an edge $e\in Z$, then $C$ contains the path replacing $e$. By Lemma \ref{lem:odd-subdivision}, both frames of $C$ meet $B^c$. It therefore remains to consider cycles $C_0$ with $E(C_0)\cap Z=\emptyset$. In $R_\Psi-Z$, all vertices $g_i$, $c_\ell^W$, and $c_\ell^B$ have degree one. Hence $C_0$ contains none of them and uses only edges of the variable-module paths, ring connectors and the edges $f_i^s$ for $1\le i\le p$ and $s\in\{0,1\}$. 

Suppose $C_0$ contains no ring connector edge. Then $C_0$ lies entirely in one variable module, indexed by $i$. If $u_i\in V(C_0)$, then $b_{i0}^0,b_{i0}^1\in V(C_0)$. Consequently, $g_i$ is isolated in $R_\Psi-V(C_0)$. Thus $C_0$, and hence $C$, is not conformal. If $v_i\in V(C_0)$ but $u_i\notin V(C_0)$, then $C_0$ uses both $\ell_i^0$ and $\ell_i^1$. Such a cycle must pass through an edge $f_i^s$, so $1\le i\le p$. The edges $\ell_i^0$ and $\ell_i^1$ also lie on $C$ and meet at $v_i$. As adjacent edges of an even cycle belong to different frames, these two edges of $B^c$ meet both frames of $C$. Finally, a cycle containing neither $u_i$ nor $v_i$ must be the $4$-cycle with frames $U_i$ and $J_i$ for some $1\le i\le p$. Its frame $U_i$ meets $S$ in $d_i^{1-\alpha_i}$, while $J_i\subseteq B^c$.

Suppose now that $C_0$ uses a ring connector. Since the ring connectors are the only links between distinct variable modules in $R_\Psi-Z$, $C_0$ uses them all and contains a segment from $u_i$ to $v_i$ in every module. Orient $C$ so that it traverses each variable module from $u_i$ to $v_i$. For each $1\le i\le p$, $\ell_i^{s_i}$ are all traversed from black to white and therefore lie in the same frame of $C$. As $p\ge1$ and $\ell_i^{s_i}\in B^c$, this frame contains an edge of $S$. Suppose that the segment from $u_i$ to $v_i$ uses $f_i^0$ or $f_i^1$ for some $1\le i\le p$. If it uses exactly one of these edges, either that edge is adjacent to $\ell_i^{s_i}$, so both frames contain an edge of $B^c$, or the segment also uses both edges of $U_i$. In the latter case, the edges of $U_i$ lie in the frame opposite $\ell_i^{s_i}$, and one of them belongs to $T_\alpha$. If the segment uses both $f_i^0$ and $f_i^1$, they lie in the frame opposite $\ell_i^{s_i}$ and both belong to $B^c$. Thus $S$ contains an edge of each frame whenever such an $f_i$ edge occurs.

It remains to consider the case in which $C$ uses none of the edges $f_i^0,f_i^1$. Then, for every $1\le i\le n$, the segment of $C_0$ from $u_i$ to $v_i$ is exactly $P_i^0$ or $P_i^1$. For each $1\le i\le n$, set $\nu_i=0$ if the segment of $C_0$ from $u_i$ to $v_i$ is $P_i^0$, and set $\nu_i=1$ if it is $P_i^1$. This defines an assignment $\nu=(\nu_1,\ldots,\nu_n)$ to the variables of $\Psi$. Its corresponding cycle $C$ uses no edge $f_i^s$ and no path replacing an edge of $Z$. Thus the only edges of $B^c$ on $C$ are $\ell_i^{\nu_i}$ for $1\le i\le p$, which lie in the same frame by the preceding argument. The other frame meets $S$ if and only if $C$ contains $d_i^{1-\alpha_i}$ for some $1\le i\le p$. Since $C$ uses $d_i^{\nu_i}$ in the $i$th module, this occurs exactly when $\nu_i\ne\alpha_i$ for some $1\le i\le p$. Hence the other frame is disjoint from $S$ precisely when $\nu_i=\alpha_i$ for every $1\le i\le p$.

We next determine whether this cycle $C_0$ is conformal in $R_\Psi$. After deleting $V(C_0)$, match each $g_i$ to $b_{i0}^{1-\nu_i}$ and pair $a_{i\ell}^{1-\nu_i}$ with $b_{i\ell}^{1-\nu_i}$ for $1\le\ell\le r$. If $\Psi(\nu)$ is true, choose a true literal $(i,\tau)$ in each clause $D_\ell$. Since $\nu_i=\tau$, the vertices $a_{i\ell}^{1-\tau}$ and $b_{i\ell}^{1-\tau}$ lie outside $C_0$. Replace the edge joining them by the two corresponding clause port edges. The replacements for different clauses use different indices $\ell$, so the resulting edges form a perfect matching of $R_\Psi-V(C_0)$. Conversely, if $\Psi(\nu)$ is false, some clause $D_\ell$ has no true literal. For every literal $(i,\tau)$ of $D_\ell$, we have $\nu_i=1-\tau$, so both $a_{i\ell}^{1-\tau}$ and $b_{i\ell}^{1-\tau}$ belong to $V(C_0)$. Consequently, both $c_\ell^W$ and $c_\ell^B$ are isolated in $R_\Psi-V(C_0)$, which therefore has no perfect matching. By Lemma \ref{lem:odd-subdivision}, $C$ is conformal in $H_\Psi$ exactly when $\Psi(\nu)$ is true. 

The set $T_\alpha$ fixes the assignment $\alpha$ to $X$, whereas the values $\nu_j$ for $p<j\le n$ are unrestricted and give an assignment $\beta$ to $Y$. Thus a conformal cycle with a frame disjoint from $S$ exists if and only if $\Psi(\alpha,\beta)$ is true for some assignment $\beta$ to $Y$. The desired equivalence follows from Lemma~\ref{lem:signatures}.
\end{proof}

\begin{lemma}\label{lem:cf-gap}
If there is an assignment $\alpha$ to $X$ such that $\Psi(\alpha,\beta)$ is false for every assignment $\beta$ to $Y$, then $\cext_{B^c}(H_\Psi)=p$. Otherwise, $\cext_{B^c}(H_\Psi)=p+1$.
\end{lemma}
\begin{proof}
By Lemma~\ref{lem:cf-square}, $\cext_{B^c}(H_\Psi)\ge p$. If $T$ is an extension of size $p$ to a complete forcing set, then for each $1\le i\le p$ we have $T\cap U_i=\{d_i^{s_i}\}$ for some $s_i\in\{0,1\}$. Setting $\alpha_i=1-s_i$ gives $T=T_\alpha$. Conversely, for every assignment $\alpha$ to $X$, the set $T_\alpha$ consists of $p$ edges outside $B^c$. By Lemma~\ref{lem:cf-cycles}, $\cext_{B^c}(H_\Psi)=p$ if and only if there is an assignment $\alpha$ to $X$ such that $\Psi(\alpha,\beta)$ is false for every assignment $\beta$ to $Y$.

To prove the upper bound, fix any assignment $\alpha$ to $X$, and set $S'=B^c\cup T_\alpha\cup\{v_1z_1\}$. If a conformal cycle uses a path replacing an edge of $Z$, both of its frames contain an edge of $B^c$ by Lemma \ref{lem:odd-subdivision}. If it uses neither such a path nor a ring connector, the local-cycle analysis in the proof of Lemma \ref{lem:cf-cycles} shows that both frames contain an edge of $B^c\cup T_\alpha$. Every remaining conformal cycle uses all ring connectors and contains the path $\langle B_1^s,v_1,z_1\rangle$ for some $s\in\{0,1\}$. The two edges of this path, $\ell_1^s\in B^c$ and $v_1z_1\in S'$, lie in opposite frames. Thus both frames of every conformal cycle contain an edge of $S'$. By Lemma \ref{lem:signatures}, $S'$ is a complete forcing set. Since $|S'\setminus B^c|=p+1$, we obtain $\cext_{B^c}(H_\Psi)\le p+1$.
\end{proof}

\begin{proof}[Proof of Theorem \ref{thm:main-complete}]
Given $\Psi(X,Y)$, construct $H_\Psi$ and $B^c$ as above. Let $B$ consist of the edges of $B^c$ that belong to at least one perfect matching of $H_\Psi$. An edge in $B^c\setminus B$ belongs to no perfect matching, so deleting it from the specified set does not change the minimum number of edges needed to obtain a complete forcing set. Hence $\cext_B(H_\Psi)=\cext_{B^c}(H_\Psi)$. To find $B$ in polynomial time, test for each $uv\in B^c$ whether $H_\Psi-\{u,v\}$ has a perfect matching.

Attach the complete forcing block described in Section~3 at each edge of $B$, and denote the resulting graph by $G$. By Theorem \ref{thm:cf-compiler}, $\cf(G)=2|B|+\cext_B(H_\Psi)$. Set $K=2|B|+p$. Lemma \ref{lem:cf-gap} now gives $\cf(G)\le K$ exactly when there is an assignment $\alpha$ to $X$ such that $\Psi(\alpha,\beta)$ is false for every assignment $\beta$ to $Y$.

The graph $H_\Psi$ is connected, matchable, and bipartite, has maximum degree at most three, and has at most two edges of $B$ incident with any vertex. The construction in Section~3 preserves the first three properties and produces a graph of maximum degree at most five. Its size is polynomial in the size of $\Psi$. Thus the equivalence above is a polynomial-time reduction under the stated graph restrictions. Membership in $\STwo$ follows from Proposition \ref{prop:membership}.
\end{proof}

\section{The maximum forcing number}\label{sec:max-forcing}

Starting from a source instance $\Psi(X,Y)$, introduce two new universal variables $h,t$ and form $\Psi'(X,Y')=\Psi(X,Y)\wedge\bigwedge_{z\in X\cup Y}(z\vee h\vee t)$, where $Y'=Y\cup\{h,t\}$. For every fixed assignment $\alpha$ to $X$, the statement $\forall\beta\in\{0,1\}^{Y}\,\neg\Psi(\alpha,\beta)$ holds if and only if $\forall\beta'\in\{0,1\}^{Y'}\,\neg\Psi'(\alpha,\beta')$ holds. Indeed, every satisfying assignment of $\Psi'$ restricts to one of $\Psi$, while any satisfying assignment of $\Psi$ extends to one of $\Psi'$ by setting $h=1$. Thus the original and enlarged quantified formulas have the same truth value. The added clauses contain three distinct variables and make the variable-clause incidence graph of $\Psi'$ connected. For the remainder of this section, we retain the notation $\Psi(X,Y)$ for the enlarged formula, relabeling its variables so that $X=\{x_1,\ldots,x_p\}$ and $Y=\{y_{p+1},\ldots,y_n\}$. Let $D_1,\ldots,D_m$ be the clauses of the enlarged formula.

\subsection{Construction of $K_\Psi$}

Let $r=m+1$ and $R=nr$. For each $1\le i\le n$, $0\le\ell<r$, and $s\in\{0,1\}$, introduce a white vertex $w_{i\ell s}$ and a black vertex $b_{i\ell s}$. Join $w_{i\ell s}$ to $b_{i\ell s}$, and call this a vertical edge. The $2R$ vertical edges form a perfect matching $M_0$ of the graph constructed below. We call $\ell$ the slot index and $s$ the phase of the corresponding pair of vertices.

For each $i$ and $\ell$, add the two edges $w_{i\ell1}b_{i\ell0}$ and $w_{i\ell0}b_{i\ell1}$ within the same slot. Also add
\begin{equation}\label{eq:core-between}
e_{i\ell}^{+}=w_{i\ell0}b_{i,\ell+1,1},
\qquad
e_{i\ell}^{-}=w_{i,\ell+1,1}b_{i\ell0},
\end{equation}
where the slot indices are taken modulo $r$. These edges connect successive slots of the same variable.

For each $0\le\ell<m$, assign $D_{\ell+1}$ to slot $\ell$ and write its three literals in a fixed order as $(i_0,\tau_0)$, $(i_1,\tau_1)$, and $(i_2,\tau_2)$. Here $i_j$ is the index of the variable occurring in the $j$th literal, and $\tau_j$ is the value that makes that literal true. The literal $(i_j,\tau_j)$ corresponds to the vertical edge $w_{i_j\ell\tau_j}b_{i_j\ell\tau_j}$ in slot $\ell$ of variable $i_j$. Add the three clause edges $w_{i_1\ell\tau_1}b_{i_0\ell\tau_0}$, $w_{i_2\ell\tau_2}b_{i_1\ell\tau_1}$ and $w_{i_0\ell\tau_0}b_{i_2\ell\tau_2}$. Together with the three corresponding vertical edges, they form an $M_0$-alternating $6$-cycle. 

\begin{figure}[ht]
\centering
\resizebox{\linewidth}{!}{%
\begin{tikzpicture}[
  x=1cm,y=1cm,
  whitevertex/.style={circle,draw=black,fill=white,inner sep=0pt,minimum size=5pt},
  blackvertex/.style={circle,draw=black,fill=black,inner sep=0pt,minimum size=5pt},
  matching/.style={black,very thick},
  Pplus/.style={blue!65!black,thick},
  Pminus/.style={green!50!black,thick},
  clauseedge/.style={red!75!black,thick},
  clearcrossing/.style={preaction={draw=white,line width=3pt}}
]
\foreach \s/\xl/\xr in {zero/0/1.8,one/3.8/5.6,prelast/9.6/11.4,last/13.4/15.2} {
  \coordinate (\s-b1) at (\xl,1.6);
  \coordinate (\s-w1) at (\xl,0);
  \coordinate (\s-w0) at (\xr,1.6);
  \coordinate (\s-b0) at (\xr,0);
  \draw[matching] (\s-b1)--(\s-w1) (\s-w0)--(\s-b0);
  \draw (\s-b1)--(\s-w0) (\s-w1)--(\s-b0);
}

\draw[Pminus] (zero-w0)--(one-b1) (prelast-w0)--(last-b1);
\draw[Pplus] (zero-b0)--(one-w1) (prelast-b0)--(last-w1);
\draw[Pplus,rounded corners=8pt] (last-w0)--(15.8,1.6)--(15.8,3.5)--(-0.6,3.5)--(-0.6,1.6)--(zero-b1);
\draw[Pminus,rounded corners=8pt] (last-b0)--(15.8,0)--(15.8,-1.25)--(-0.6,-1.25)--(-0.6,0)--(zero-w1);

\node[blackvertex,label=above:{$b_{i01}$}] at (zero-b1) {};
\node[whitevertex,label=below:{$w_{i01}$}] at (zero-w1) {};
\node[whitevertex,label=above:{$w_{i00}$}] at (zero-w0) {};
\node[blackvertex,label=below:{$b_{i00}$}] at (zero-b0) {};

\node[blackvertex,label=above:{$b_{i11}$}] at (one-b1) {};
\node[whitevertex,label=below:{$w_{i11}$}] at (one-w1) {};
\node[whitevertex,label=above:{$w_{i10}$}] at (one-w0) {};
\node[blackvertex,label=below:{$b_{i10}$}] at (one-b0) {};

\node[blackvertex,label=above:{$b_{i,r-2,1}$}] at (prelast-b1) {};
\node[whitevertex,label=below:{$w_{i,r-2,1}$}] at (prelast-w1) {};
\node[whitevertex,label=above:{$w_{i,r-2,0}$}] at (prelast-w0) {};
\node[blackvertex,label=below:{$b_{i,r-2,0}$}] at (prelast-b0) {};

\node[blackvertex,label=above:{$b_{i,r-1,1}$}] at (last-b1) {};
\node[whitevertex,label=below:{$w_{i,r-1,1}$}] at (last-w1) {};
\node[whitevertex,label=above:{$w_{i,r-1,0}$}] at (last-w0) {};
\node[blackvertex,label=below:{$b_{i,r-1,0}$}] at (last-b0) {};

\node at (-1.2,2.7) {\textup{(a)}};
\node at (0.9,2.65) {slot $0$};
\node at (4.7,2.65) {slot $1$};
\node at (10.5,2.65) {slot $r-2$};
\node at (14.3,2.65) {slot $r-1$};
\node at (7.6,1.6) {$\cdots$};
\node at (7.6,0) {$\cdots$};

\node[text=green!50!black] at (2.8,1.33) {$e_{i0}^{+}$};
\node[text=blue!65!black] at (2.8,0.31) {$e_{i0}^{-}$};
\node[text=green!50!black] at (12.4,1.31) {$e_{i,r-2}^{+}$};
\node[text=blue!65!black] at (12.4,0.31) {$e_{i,r-2}^{-}$};
\node[text=blue!65!black,fill=white,inner sep=1pt] at (7.6,3.5) {$e_{i,r-1}^{+}$};
\node[text=green!50!black,fill=white,inner sep=1pt] at (7.6,-1.25) {$e_{i,r-1}^{-}$};

\draw[gray!55,densely dotted] (-1.3,-2.15)--(16.5,-2.15);
\begin{scope}[yshift=-1.2cm]
\coordinate (cw0) at (2.1,-3.2);
\coordinate (cb0) at (2.1,-5.0);
\coordinate (cw1) at (7.6,-3.2);
\coordinate (cb1) at (7.6,-5.0);
\coordinate (cw2) at (13.1,-3.2);
\coordinate (cb2) at (13.1,-5.0);

\draw[matching] (cw0)--(cb0) (cw1)--(cb1) (cw2)--(cb2);
\draw[clauseedge] (cw1)--(cb0) (cw2)--(cb1);
\draw[clauseedge,clearcrossing] (cw0)--(cb2);

\node at (-1.2,-2.15) {\textup{(b)}};
\node at (2.1,-2.15) {$x_1$};
\node at (7.6,-2.15) {$\neg y_2$};
\node at (13.1,-2.15) {$y_3$};

\node[whitevertex,label=left:{$w_{i_0\ell1}$}] at (cw0) {};
\node[blackvertex,label=left:{$b_{i_0\ell1}$}] at (cb0) {};
\node[whitevertex,label=above right:{$w_{i_1\ell0}$}] at (cw1) {};
\node[blackvertex,label=below right:{$b_{i_1\ell0}$}] at (cb1) {};
\node[whitevertex,label=right:{$w_{i_2\ell1}$}] at (cw2) {};
\node[blackvertex,label=right:{$b_{i_2\ell1}$}] at (cb2) {};
\end{scope}
\end{tikzpicture}%
}
\caption{Local configurations in $K_\Psi$: (a) slots $0,1,r-2,r-1$ of the variable indexed by $i$ when $r\ge5$, with the intermediate slots omitted, and (b) the $M_0$-alternating $6$-cycle associated with $D_{\ell+1}=(x_1\vee\neg y_2\vee y_3)$, where $i_0,i_1,i_2$ denote the indices of $x_1,y_2,y_3$, respectively. Blue and green edges in (a) belong to $P_+$ and $P_-$, respectively, while red edges in (b) are the clause edges.}
\label{fig:formula-graph}
\end{figure}
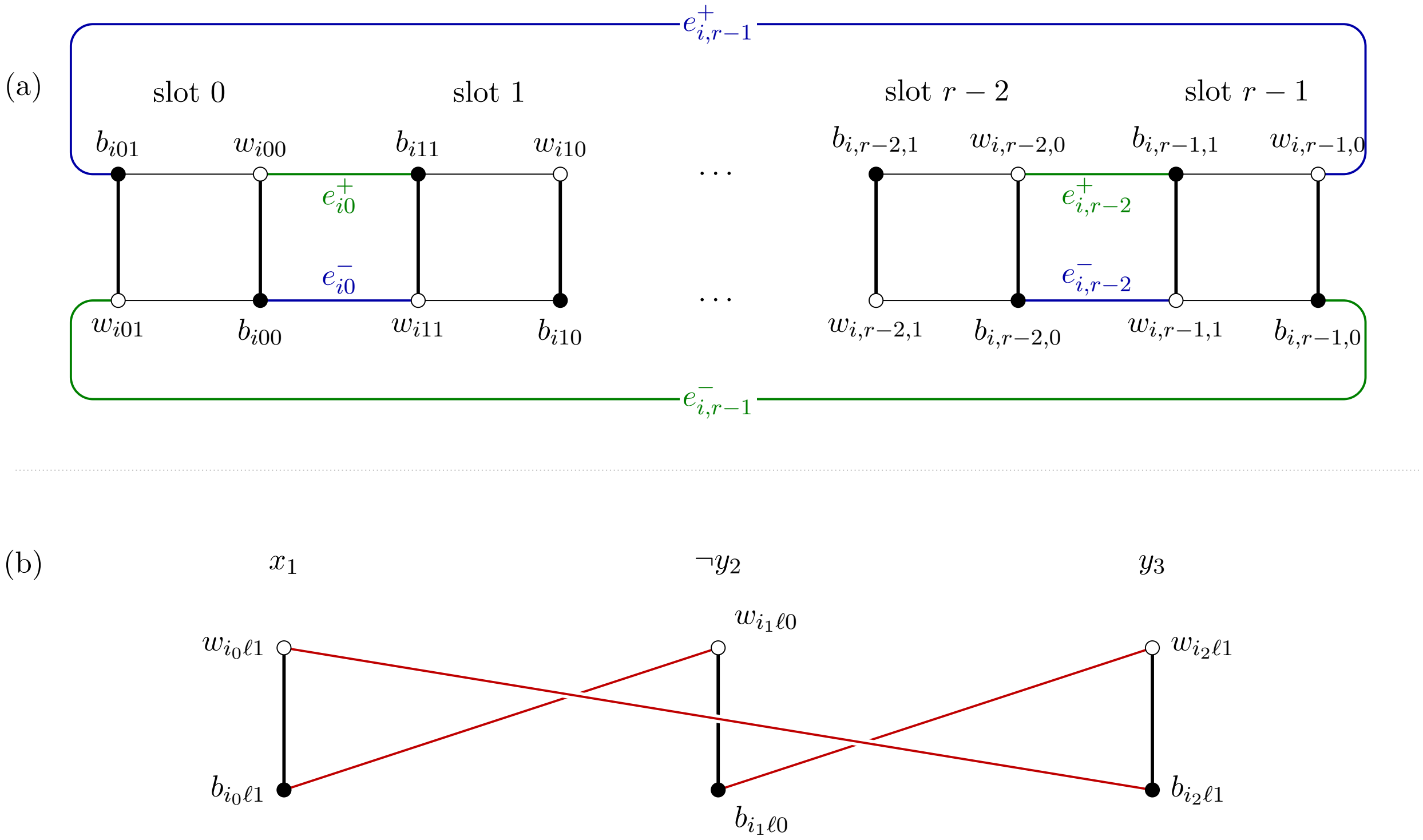

The final slot $r-1$ has no clause edges and will be used to attach the outer-variable selectors. Denote the resulting graph by $K_\Psi$ (see Fig. \ref{fig:formula-graph}). It has $4R$ vertices, $6R+3m$ edges, and maximum degree at most four. Every vertex in the final slot has degree three.

\subsection{Forcing sets for perfect matchings of $K_\Psi$}

For a satisfying assignment $\gamma=(\gamma_1,\ldots,\gamma_n)$ of $\Psi$, define
$U=\{w_{i\ell\gamma_i},b_{i\ell\gamma_i}:1\le i\le n,\ 0\le\ell<r\}$. We also define two matchings of $K_\Psi$ by
\begin{align*}
P_+&=\{e_{i\ell}^{-}:1\le i\le n,\ 0\le\ell<r-1\}\cup\{e_{i,r-1}^{+}:1\le i\le n\},\\
P_-&=\{e_{i\ell}^{+}:1\le i\le n,\ 0\le\ell<r-1\}\cup\{e_{i,r-1}^{-}:1\le i\le n\}.
\end{align*}
The endpoint sets $W_+=V(P_+)$ and $W_-=V(P_-)$ partition $V(K_\Psi)$, and $|P_+|=|P_-|=R$. For $\sigma\in\{+,-\}$, every edge of $P_\sigma$ joins opposite phases of the same variable, while every vertical edge has one endpoint in $W_+$ and the other in $W_-$. Consequently, $|U\cap W_+|=|U\cap W_-|=R$.

Let $N$ be any perfect matching of $K_\Psi$. Orient the edges of $N$ from black to white and all other edges of $K_\Psi$ from white to black, and denote the resulting digraph by $D(K_\Psi,N)$. Its directed cycles are precisely the $N$-alternating cycles. For an edge set $T$, the notation $D(K_\Psi,N)-V(T)$ means that both endpoints of every edge in $T$ are deleted from this digraph. 


For $\sigma\in\{+,-\}$, put
\begin{align*}
L_\sigma&=\{e\in N:e\text{ has an endpoint in }U\cap W_\sigma\},&
J_\sigma&=N\cap P_\sigma,\\
T_+&=(L_+\setminus J_+)\cup J_-,&
T_-&=(L_-\setminus J_-)\cup J_+.
\end{align*}
The exchange of $J_+$ and $J_-$ accounts for the reversal in direction when an edge of $P_+$ or $P_-$ belongs to $N$. In forming $T_\sigma$, we replace $J_\sigma=N\cap P_\sigma$ by $J_{-\sigma}$ so that deleting $V(T_+)$ eliminates edges directed toward smaller slot indices, while deleting $V(T_-)$ eliminates those directed toward larger slot indices.

\begin{lemma}\label{lem:exchange-cost}
The sets $T_+$ and $T_-$ are subsets of $N$ satisfying $|T_+|+|T_-|=|L_+|+|L_-|\le 2R$. Each of them contains every vertical edge $w_{i\ell\gamma_i}b_{i\ell\gamma_i}$ that belongs to $N$.
\end{lemma}
\begin{proof}
Every edge of $P_\sigma$ has exactly one endpoint in $U$. Since each edge $e\in J_\sigma$ belongs to $P_\sigma$, it joins vertices in opposite phases of some variable $i$, both of which lie in $W_\sigma$. Its endpoint in phase $\gamma_i$ also belongs to $U$, and therefore $e\in L_\sigma$. By contrast, both endpoints of every edge of $J_{-\sigma}$ belong to $W_{-\sigma}$, which is disjoint from $W_\sigma$. Hence no edge of $J_{-\sigma}$ belongs to $L_\sigma$. It follows that $|T_\sigma|=|L_\sigma|-|J_\sigma|+|J_{-\sigma}|$. Adding the identities for $\sigma=+$ and $\sigma=-$ gives $|T_+|+|T_-|=|L_+|+|L_-|$. Because the edges of $N$ are pairwise disjoint, at most $|U\cap W_\sigma|=R$ of them can be incident with $U\cap W_\sigma$. Since $L_\sigma$ consists of edges of the matching $N$ incident with $U\cap W_\sigma$, we have $|L_\sigma|\le |U\cap W_\sigma|=R$ for each $\sigma\in\{+,-\}$. Thus $|T_+|+|T_-|\le 2R$. Let $e=w_{i\ell\gamma_i}b_{i\ell\gamma_i}$ be a vertical edge of $N$. One endpoint of $e$ lies in $U\cap W_+$ and the other in $U\cap W_-$, so $e\in L_+\cap L_-$. Since $P_+\cup P_-$ contains no vertical edges, $e\notin J_+\cup J_-$, and the definitions of $T_+$ and $T_-$ give $e\in T_+\cap T_-$.
\end{proof}

\begin{lemma}\label{lem:exchange-monotone}
For $\sigma\in\{+,-\}$, every edge of $D(K_\Psi,N)-V(T_\sigma)$ directed from a vertex in slot $\ell$ to a vertex in slot $k$ satisfies $k\ge\ell$ when $\sigma=+$ and $k\le\ell$ when $\sigma=-$.
\end{lemma}
\begin{proof}
It suffices to prove the assertion for $\sigma=+$. The same argument with $+$ and $-$ interchanged gives $k\le\ell$ when $\sigma=-$. The only edges joining different slots are the edges $e_{i\ell}^{+}$ and $e_{i\ell}^{-}$. For $0\le\ell<r-1$, an edge $e_{i\ell}^{-}$ outside $N$ is directed from $w_{i,\ell+1,1}$ to $b_{i\ell0}$, decreasing the slot index from $\ell+1$ to $\ell$. Likewise, an edge $e_{i,r-1}^{+}$ outside $N$ is directed from slot $r-1$ to slot $0$. These are precisely the edges of $P_+\setminus N$. For edges belonging to $N$, the orientation is from black to white. Hence the edges of $P_+\cap N$ increase the slot index, whereas those of $P_-\cap N$ decrease it. The latter are precisely the edges of $J_-=P_-\cap N$, none of which survives in $D(K_\Psi,N)-V(T_+)$ because $J_-\subseteq T_+$.

It remains to show that the edges of $P_+\setminus N$, which also decrease the slot index but do not belong to $T_+\subseteq N$, disappear as well. Let $e\in P_+\setminus N$. Its endpoints have opposite phases and both lie in $W_+$, so exactly one of them, say $u$, belongs to $U\cap W_+$. If $f$ is the edge of $N$ incident with $u$, then $f\in L_+$. The edges $e$ and $f$ are distinct and share the endpoint $u$. As $e\in P_+$ and $P_+$ is a matching, we have $f\notin P_+$ and hence $f\notin J_+$. Since $f\in L_+\setminus J_+\subseteq T_+$, its endpoint $u$ lies in $V(T_+)$. The edge $e$, which is also incident with $u$, therefore disappears in $D(K_\Psi,N)-V(T_+)$. Both types of edges that decrease the slot index have therefore been eliminated.
\end{proof}

\begin{lemma}\label{lem:exchange-local}
For each $\sigma\in\{+,-\}$, $T_\sigma$ contains an edge of every $N$-alternating $4$-cycle contained in a single slot, as well as a clause edge of every clause whose three clause edges belong to $N$.
\end{lemma}
\begin{proof}
Consider an $N$-alternating $4$-cycle on the vertices $w_{i\ell0},b_{i\ell0},w_{i\ell1},b_{i\ell1}$. If its two edges in $N$ are vertical, then $w_{i\ell\gamma_i}b_{i\ell\gamma_i}\in T_\sigma$ by Lemma \ref{lem:exchange-cost}. Otherwise, its two edges in $N$ are $w_{i\ell0}b_{i\ell1}$ and $w_{i\ell1}b_{i\ell0}$. Let $u_\sigma$ be the unique vertex in $\{w_{i\ell\gamma_i},b_{i\ell\gamma_i}\}\cap W_\sigma$, and let $e_\sigma\in N$ be incident with $u_\sigma$. Since $u_\sigma\in U\cap W_\sigma$, we have $e_\sigma\in L_\sigma$. The edge $e_\sigma$ lies within slot $\ell$, whereas every edge of $P_\sigma$ joins different slots. Hence $e_\sigma\notin J_\sigma$ and $e_\sigma\in T_\sigma$.

Now suppose that all three clause edges of a clause belong to $N$. Choose a literal $(i,\tau)$ of that clause with $\gamma_i=\tau$, and let $\ell$ be its slot. Exactly one of $w_{i\ell\tau}$ and $b_{i\ell\tau}$, say $u$, belongs to $W_\sigma$. Each of these two vertices is incident with a clause edge belonging to $N$. Hence the edge $e\in N$ incident with $u$ is a clause edge. Since $u\in U\cap W_\sigma$, we have $e\in L_\sigma$. Moreover, since $e$ joins vertices in the same slot, whereas every edge of $P_\sigma$ joins vertices in different slots, we have $e\notin J_\sigma$ and hence $e\in L_\sigma\setminus J_\sigma\subseteq T_\sigma$.
\end{proof}

The following theorem shows that a satisfying assignment of $\Psi$ yields a uniform bound on the forcing numbers of all perfect matchings of $K_\Psi$.

\begin{theorem}\label{thm:core-bound}
If $\Psi(\gamma)$ is true, then every $N\in\MM(K_\Psi)$ has a forcing set of size at most $R$ that contains every vertical edge $w_{i\ell\gamma_i}b_{i\ell\gamma_i}$ belonging to $N$.
\end{theorem}
\begin{proof}
We prove that each of $T_+$ and $T_-$ is a forcing set of $N$. Fix $\sigma\in\{+,-\}$ and suppose that $D(K_\Psi,N)-V(T_\sigma)$ contains a directed cycle $C$. By Lemma \ref{lem:exchange-monotone}, the slot indices along $C$ are nondecreasing when $\sigma=+$ and nonincreasing when $\sigma=-$. Since $C$ is closed, the monotonicity of its slot indices forces all its vertices to lie in the same slot. 

If $C$ contains no clause edge, it cannot pass between distinct variable modules and is therefore the $4$-cycle on the two phases of one variable. As $C$ is directed and hence $N$-alternating, Lemma \ref{lem:exchange-local} gives an edge of $C$ in $T_\sigma$, contradicting the fact that $C$ lies in $D(K_\Psi,N)-V(T_\sigma)$.

Suppose that $C$ uses a clause edge, and let $\ell$ be its slot. The only edges in slot $\ell$ joining distinct variable modules are the three clause edges of $D_{\ell+1}$. Since the three literals of $D_{\ell+1}$ involve distinct variables, each of these modules is incident with exactly two clause edges. Since $C$ crosses the boundary of each variable module an even number of times, its use of one clause edge forces it to use the other two. For each literal $(i,\tau)$ of $D_{\ell+1}$, the segment of $C$ within the $i$th variable module joins $b_{i\ell\tau}$ to $w_{i\ell\tau}$. This segment is either the vertical edge $b_{i\ell\tau}w_{i\ell\tau}$ or the path $\langle b_{i\ell\tau},w_{i\ell,1-\tau},b_{i\ell,1-\tau},w_{i\ell\tau}\rangle$. Since $C$ is $N$-alternating, the two clause edges incident with this module either both belong to $N$ or neither does. Applying this to the three modules shows that all three clause edges have the same membership in $N$.

If all three clause edges belong to $N$, Lemma \ref{lem:exchange-local} gives a clause edge in $E(C)\cap T_\sigma$, contradicting the fact that $C$ lies in $D(K_\Psi,N)-V(T_\sigma)$. If none of the three clause edges belongs to $N$, the first and third edges of every three-edge segment of $C$ within a variable module belong to $N$. These are the two nonvertical edges of an $N$-alternating $4$-cycle, so Lemma \ref{lem:exchange-local} guarantees that at least one of them belongs to $T_\sigma$, which is impossible because $C$ lies in $D(K_\Psi,N)-V(T_\sigma)$. Thus, for each literal $(j,\tau)$ of $D_{\ell+1}$, the segment of $C$ in the $j$th variable module is the vertical edge $w_{j\ell\tau}b_{j\ell\tau}$. Since $C$ is $N$-alternating and its three clause edges lie outside $N$, the three vertical edges on $C$ belong to $N$. As $\gamma$ satisfies $D_{\ell+1}$, one of these edges is $w_{i\ell\gamma_i}b_{i\ell\gamma_i}$ for some $i$, which belongs to $T_\sigma$ by Lemma \ref{lem:exchange-cost}, contradicting the choice of $C$.

The argument above shows that both $T_+$ and $T_-$ force $N$. By Lemma \ref{lem:exchange-cost}, their sizes sum to at most $2R$, so at least one has size at most $R$, while both contain every vertical edge $w_{i\ell\gamma_i}b_{i\ell\gamma_i}$ belonging to $N$.
\end{proof}

\subsection{Canonical matchings and an outer-variable selector}

When $\Psi$ is satisfiable, Theorem \ref{thm:core-bound} gives $f(K_\Psi,N)\le R$ for every $N\in\MM(K_\Psi)$. We next consider the perfect matching $M_0$ consisting of all $2R$ vertical edges of $K_\Psi$, and show that a forcing set containing exactly $R$ edges of $M_0$ determines a satisfying assignment of $\Psi$.

\begin{lemma}\label{lem:core-canonical}
Let $G$ contain $K_\Psi$ as an induced subgraph, and let $M$ be a perfect matching of $G$ containing $M_0$. Every forcing set $S$ of $M$ satisfies $|S\cap M_0|\ge R$. If equality holds, then there is an assignment $\gamma=(\gamma_1,\ldots,\gamma_n)$ satisfying $\Psi$ such that $S\cap M_0=\{w_{i\ell\gamma_i}b_{i\ell\gamma_i}:1\le i\le n,\ 0\le\ell<r\}$.
\end{lemma}

\begin{proof}
Since $M_0\subseteq M$, every $M_0$-alternating cycle of $K_\Psi$ is also $M$-alternating in $G$. For each $1\le i\le n$ and $0\le\ell<r$, consider the $4$-cycle $\langle w_{i\ell0},b_{i\ell0}, w_{i\ell1},b_{i\ell1}\rangle$. Its two vertical edges belong to $M_0\subseteq M$, so this cycle is $M$-alternating. Thus $S$ contains at least one of these two edges for every pair $(i,\ell)$. The $nr$ pairs are disjoint, so $|S\cap M_0|\ge nr=R$.

Suppose $|S\cap M_0|=R$, so that $S$ contains exactly one vertical edge in each slot of each variable. For each $i$ and $\ell$, the vertices $w_{i\ell0},b_{i\ell0},w_{i,\ell+1,1},b_{i,\ell+1,1}$ form an $M$-alternating $4$-cycle whose two vertical edges $w_{i\ell0}b_{i\ell0}$ and $w_{i,\ell+1,1}b_{i,\ell+1,1}$ belong to $M$. If $S$ selects $w_{i\ell1}b_{i\ell1}$ in slot $\ell$, then $w_{i\ell0}b_{i\ell0}\notin S$, so $S$ must contain $w_{i,\ell+1,1}b_{i,\ell+1,1}$ to meet this cycle. As this implication holds for every $\ell$, either all slots of variable $i$ select phase $1$ or none does. Thus the selected vertical edges of variable $i$ have a common phase, denoted by $\gamma_i$.

For each clause $D_{\ell+1}$, its three associated vertical edges and three clause edges form an $M$-alternating $6$-cycle. The set $S$ contains one of its vertical edges, say $w_{i\ell\tau}b_{i\ell\tau}$ for a literal $(i,\tau)$ of $D_{\ell+1}$. As the selected phase of variable $i$ is $\gamma_i$, we have $\gamma_i=\tau$, so this literal is true under $\gamma$. Hence $\gamma$ satisfies every clause of $\Psi$.
\end{proof}

For each $1\le i\le p$, we construct a selector for variable $i$ and attach it to the final slot of that variable in $K_\Psi$ as follows. Introduce a white vertex $u_o$ and a black vertex $v_o$. For each $s\in\{0,1\}$, introduce four white vertices $u_{a_s},u_{b_s},u_{p_s},u_{q_s}$ and four black vertices $v_{a_s},v_{b_s},v_{p_s},v_{q_s}$. The two values of $s$ distinguish the two branches of the selector, which share only $u_o$ and $v_o$.

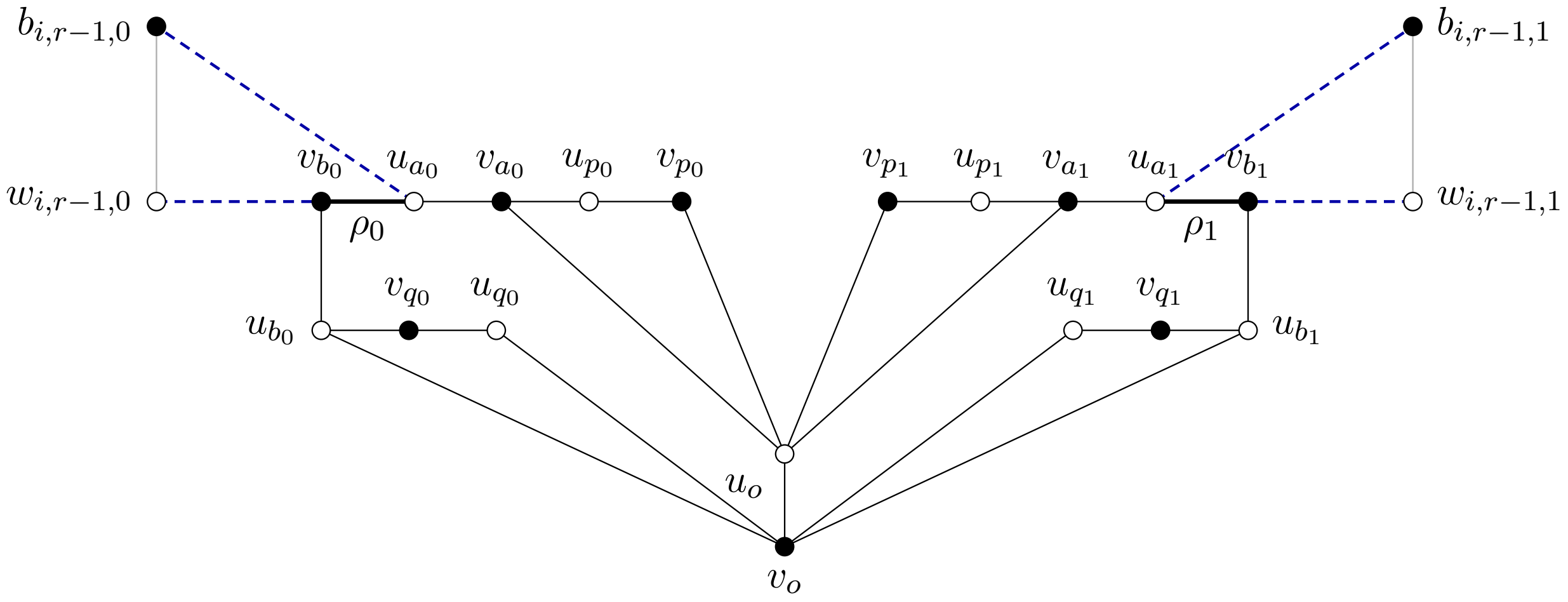
\begin{figure}[ht]
\centering
\resizebox{\linewidth}{!}{%
\begin{tikzpicture}[
  x=1cm, y=1cm,
  whitevertex/.style={circle,draw=black,fill=white,inner sep=0pt,minimum size=5pt},
  blackvertex/.style={circle,draw=black,fill=black,inner sep=0pt,minimum size=5pt}
]
\coordinate (uo) at (0,0.45);
\coordinate (vo) at (0,-0.45);

\foreach \s/\d in {0/-1,1/1} {
  \coordinate (vp\s) at ({\d*1.0},2.9);
  \coordinate (up\s) at ({\d*1.9},2.9);
  \coordinate (va\s) at ({\d*2.75},2.9);
  \coordinate (ua\s) at ({\d*3.6},2.9);
  \coordinate (vb\s) at ({\d*4.5},2.9);
  \coordinate (ub\s) at ({\d*4.5},1.65);
  \coordinate (vq\s) at ({\d*3.65},1.65);
  \coordinate (uq\s) at ({\d*2.8},1.65);
  \coordinate (w\s) at ({\d*6.1},2.9);
  \coordinate (z\s) at ({\d*6.1},4.6);

  \draw (up\s)--(vp\s) (ua\s)--(va\s)
        (ub\s)--(vb\s) (uq\s)--(vq\s);
  \draw (uo)--(va\s) (uo)--(vp\s) (up\s)--(va\s)
        (ub\s)--(vo) (ub\s)--(vq\s) (uq\s)--(vo);
  \draw[very thick] (ua\s)--node[below] {$\rho_{\s}$} (vb\s);
  \draw[blue!65!black,densely dashed,thick] (w\s)--(vb\s) (ua\s)--(z\s);
  \draw[gray!65] (w\s)--(z\s);

  \node[blackvertex,label=above:{$v_{p_{\s}}$}] at (vp\s) {};
  \node[whitevertex,label=above:{$u_{p_{\s}}$}] at (up\s) {};
  \node[blackvertex,label=above:{$v_{a_{\s}}$}] at (va\s) {};
  \node[whitevertex,label=above:{$u_{a_{\s}}$}] at (ua\s) {};
  \node[blackvertex,label=above:{$v_{b_{\s}}$}] at (vb\s) {};
  \node[blackvertex,label=above:{$v_{q_{\s}}$}] at (vq\s) {};
  \node[whitevertex,label=above:{$u_{q_{\s}}$}] at (uq\s) {};
}

\draw (uo)--(vo);
\node[whitevertex,label=below left:{$u_o$}] at (uo) {};
\node[blackvertex,label=below:{$v_o$}] at (vo) {};
\node[whitevertex,label=left:{$u_{b_0}$}] at (ub0) {};
\node[whitevertex,label=right:{$u_{b_1}$}] at (ub1) {};

\node[whitevertex,label=left:{$w_{i,r-1,0}$}] at (w0) {};
\node[blackvertex,label=left:{$b_{i,r-1,0}$}] at (z0) {};
\node[whitevertex,label=right:{$w_{i,r-1,1}$}] at (w1) {};
\node[blackvertex,label=right:{$b_{i,r-1,1}$}] at (z1) {};
\end{tikzpicture}%
}
\caption{The selector for variable $i$ and its connections to $K_\Psi$, with the index $i$ omitted from the selector vertex labels. The blue dashed edges connect the selector to four vertices of $K_\Psi$, and the gray vertical edges are the only edges of $K_\Psi$ shown.}
\label{fig:selector}
\end{figure}

Add $u_ov_o$ and, for each $s\in\{0,1\}$, the four edges $u_{a_s}v_{a_s}$, $u_{b_s}v_{b_s}$, $u_{p_s}v_{p_s}$, and $u_{q_s}v_{q_s}$, referring to these nine edges as the \emph{diagonal edges}. For each $s\in\{0,1\}$, add the following seven edges: $u_ov_{a_s}$, $u_ov_{p_s}$, $u_{p_s}v_{a_s}$, $u_{a_s}v_{b_s}$, $u_{b_s}v_o$, $u_{b_s}v_{q_s}$, $u_{q_s}v_o$. Write $\rho_s=u_{a_s}v_{b_s}$ for $s\in\{0,1\}$, and call $u_o$ and $v_o$ the \emph{root vertices}. Each selector has $18$ vertices and $23$ internal edges. For each $s\in\{0,1\}$, add two edges $w_{i,r-1,s}v_{b_s}$ and $u_{a_s}b_{i,r-1,s}$ between the selector and $K_\Psi$, as shown in Fig.~\ref{fig:selector}. Denote the resulting graph by $G_\Psi$ and set $K_0=R+2p$. Thus, $G_\Psi$ has $4R+18p$ vertices, $6R+3m+27p$ edges, and maximum degree five. In each selector, only the root vertices $u_o$ and $v_o$ have degree five. The four vertices of $K_\Psi$ adjacent to that selector each have degree four in $G_\Psi$. Clearly, $G_\Psi$ is connected and bipartite, and can be constructed from $\Psi$ in polynomial time.

Fix an assignment $\alpha$ to $X$. For each $1\le i\le p$, put $s=\alpha_i$ and select the edges $u_ov_{a_s}$, $\rho_s$, and $u_{b_s}v_o$ in the selector attached to variable $i$, together with its diagonal edges $u_xv_x$ for $x\in\{p_0,q_0,p_1,q_1,a_{1-s},b_{1-s}\}$. Let $M_\alpha$ consist of $M_0$ and the edges selected in all the selectors. In each selector, the first three edges cover six distinct vertices and the six diagonal edges cover the remaining twelve. Since $M_0$ covers every vertex of $K_\Psi$, $M_\alpha$ is a perfect matching of $G_\Psi$.

\begin{lemma}\label{lem:selector-canonical}
For every assignment $\alpha$ to $X$, if $M_\alpha$ has a forcing set of size at most $K_0$, then $\Psi(\alpha,\beta)$ is true for some assignment $\beta$ to $Y$.
\end{lemma}

\begin{proof}
Let $S$ be a forcing set of $M_\alpha$ with $|S|\le K_0$. By Lemma \ref{lem:core-canonical}, we have $|S\cap M_0|\ge R$. In the selector attached to each variable $i$ with $1\le i\le p$, set $s=\alpha_i$ and consider the two $M_\alpha$-alternating $4$-cycles $\langle u_o,v_{a_s},u_{p_s},v_{p_s}\rangle$ and $\langle u_{b_s},v_o,u_{q_s},v_{q_s}\rangle$, which are vertex-disjoint and contain neither endpoint of $\rho_s$. Since a forcing set must contain an edge of $M_\alpha$ from each alternating cycle, the selectors require at least $2p$ edges of $S$ in addition to those in $M_0$. Consequently, $|S|\ge R+2p=K_0$.

Equality must therefore hold throughout. In particular, $|S\cap M_0|=R$, and $S\setminus M_0$ consists of exactly one edge from each of the $2p$ selector $4$-cycles identified above. Hence $\rho_s\notin S$ for every $1\le i\le p$. The cycle $\langle w_{i,r-1,s},v_{b_s},u_{a_s},b_{i,r-1,s}\rangle$ is $M_\alpha$-alternating, with $\rho_s$ and $w_{i,r-1,s}b_{i,r-1,s}$ as its two edges in $M_\alpha$. Because $\rho_s\notin S$, we obtain $w_{i,r-1,s}b_{i,r-1,s}\in S$.

By Lemma \ref{lem:core-canonical}, the $R$ edges of $S\cap M_0$ determine an assignment $\gamma$ satisfying $\Psi$, with all selected vertical edges of variable $i$ having phase $\gamma_i$. Since $s=\alpha_i$ and $w_{i,r-1,s}b_{i,r-1,s}\in S$ for every $1\le i\le p$, we have $\gamma|_X=\alpha$. With $\beta=\gamma|_Y$, we have $(\alpha,\beta)=\gamma$, so $\Psi(\alpha,\beta)$ is true.
\end{proof}

\subsection{All matching states of a selector}

Let $M$ be a perfect matching of $G_\Psi$. For each $1\le i\le p$, define $\mathcal R_i(M)=\{e\in M:e\text{ is incident with}$ $u_o\text{ or }v_o\}$ in the selector attached to variable $i$. Since neither $u_o$ nor $v_o$ has a neighbor in $K_\Psi$, $\mathcal R_i(M)$ equals $\{u_ov_o\}$ when $u_ov_o\in M$ and otherwise consists of two edges of that selector. For each $s\in\{0,1\}$, define the following families of edge sets:
\begin{align*}
\mathcal U_s
  &=\bigl\{\{u_ov_{a_s}\},\{u_ov_{p_s},u_{p_s}v_{a_s}\}\bigr\},\\
\mathcal V_s
  &=\bigl\{\{u_{b_s}v_o\},\{u_{b_s}v_{q_s},u_{q_s}v_o\}\bigr\}.
\end{align*}

\begin{lemma}\label{lem:selector-types}
For each $1\le i\le p$, the edges of $M$ inside the selector for variable $i$, together with the edges of $M$ joining that selector to $K_\Psi$, have exactly one of the following forms:
\begin{enumerate}[label=\textup{(\roman*)}]
\item A \emph{diagonal state} consists of all nine diagonal edges.
\item An \emph{internal state $I_s$}, where $s\in\{0,1\}$, uses an edge set from $\mathcal U_s$, an edge set from $\mathcal V_s$, and the edge $\rho_s$.
\item A \emph{straight external state $E_{ss}$}, where $s\in\{0,1\}$, uses an edge set from $\mathcal U_s$, an edge set from $\mathcal V_s$, and the two edges $u_{a_s}b_{i,r-1,s}$ and $w_{i,r-1,s}v_{b_s}$.
\item A \emph{mixed external state $E_{jk}$}, where $j,k\in\{0,1\}$ and $j\ne k$, uses an edge set from $\mathcal U_j$, an edge set from $\mathcal V_k$, and the two edges $u_{a_j}b_{i,r-1,j}$ and $w_{i,r-1,k}v_{b_k}$.
\end{enumerate}
In states \textup{(ii)}--\textup{(iv)}, every pair $u_x,v_x$ left unmatched by the edges specified for that state is matched by its diagonal edge $u_xv_x$.
\end{lemma}

\begin{proof}
Fix $1\le i\le p$ and consider its selector. If $u_ov_o\in M$, then $v_{p_s}$ must be matched to $u_{p_s}$ and $u_{q_s}$ must be matched to $v_{q_s}$ for each $s\in\{0,1\}$. These edges force $u_{a_s}v_{a_s}$ and $u_{b_s}v_{b_s}$ to belong to $M$ as well, giving the diagonal state.

Suppose $u_ov_o\notin M$. The edge of $M$ incident with $u_o$ is $u_ov_{a_j}$ or $u_ov_{p_j}$ for some $j\in\{0,1\}$. In the first case $u_{p_j}v_{p_j}$ is forced, whereas in the second case $u_{p_j}v_{a_j}$ is forced. Thus the edges covering $u_o$ and $v_{a_j}$ include a member of $\mathcal U_j$. Similarly, the edge of $M$ incident with $v_o$ is $u_{b_k}v_o$ or $u_{q_k}v_o$ for a unique $k\in\{0,1\}$. The former forces $u_{q_k}v_{q_k}$, while the latter forces $u_{b_k}v_{q_k}$, giving a member of $\mathcal V_k$.

Since $u_o$ and $v_o$ are already matched, the two vertices at any $p$- or $q$-label not covered by the selected members of $\mathcal U_j$ and $\mathcal V_k$ must be matched by their diagonal edge. The diagonal edges $u_{a_{1-j}}v_{a_{1-j}}$ and $u_{b_{1-k}}v_{b_{1-k}}$ are therefore forced, leaving $u_{a_j}$ and $v_{b_k}$ as the only selector vertices still to be matched. If $j=k$, they are matched either to each other by $\rho_j$ or through the two edges $u_{a_j}b_{i,r-1,j}$ and $w_{i,r-1,j}v_{b_j}$. These give types $I_j$ and $E_{jj}$, respectively. If $j\ne k$, then $v_{b_j}$ and $u_{a_k}$ are already matched diagonally, so $u_{a_j}$ and $v_{b_k}$ must use $u_{a_j}b_{i,r-1,j}$ and $w_{i,r-1,k}v_{b_k}$, giving type $E_{jk}$.
\end{proof}

\begin{lemma}\label{lem:selector-returns}
For every $1\le i\le p$, the vertices of the $i$th selector remaining in $D(G_\Psi,M)-V(\mathcal R_i(M))$ induce an acyclic digraph. The possible directed paths through the $i$th selector between vertices of $K_\Psi$ are listed in Table~\ref{tab:selector-returns}.
\end{lemma}
\vspace{-0.2in}
\begin{table}[ht]
\centering
\begin{tabular}{ll}
\toprule
State & Possible directed path through the selector\\
\midrule
Diagonal state & none\\
$I_s$ & $w_{i,r-1,s}\leadsto b_{i,r-1,s}$\\
$E_{ss}$ & $b_{i,r-1,s}\leadsto w_{i,r-1,s}$\\
$E_{jk}$, $j\ne k$ & none\\
\bottomrule
\end{tabular}
\caption{Possible directed paths of $D(G_\Psi,M)-V(\mathcal R_i(M))$ through the $i$th selector.}\label{tab:selector-returns}
\end{table}

\begin{proof}
Deleting the root vertices $u_o,v_o$, which belong to $V(\mathcal R_i(M))$, leaves the two vertex-disjoint paths $\langle v_{p_s},u_{p_s},v_{a_s},u_{a_s},v_{b_s},u_{b_s},v_{q_s},u_{q_s}\rangle$, $s\in\{0,1\}$. Deleting any other vertices in $V(\mathcal R_i(M))$ leaves a subgraph of these paths, so the remaining selector vertices induce no directed cycle. For each $s\in\{0,1\}$, the only edges between $K_\Psi$ and the vertices of the path indexed by $s$ are $w_{i,r-1,s}v_{b_s}$ and $u_{a_s}b_{i,r-1,s}$. Note that a directed path
through the selector must use both of these edges and $\rho_s$.

In the diagonal state, none of the four edges between the selector and $K_\Psi$ belongs to $M$. After the root vertices are deleted, a directed path entering the selector from $K_\Psi$ cannot return to $K_\Psi$.

In a state $I_s$, the edge $\rho_s$ belongs to $M$, whereas the two edges joining the selector to $K_\Psi$ do not. Their orientations give the directed path $w_{i,r-1,s}\to v_{b_s}\to u_{a_s}\to b_{i,r-1,s}$.

In a state $E_{ss}$, the two joining edges belong to $M$ and $\rho_s$ does not, giving the reverse path $b_{i,r-1,s}\to u_{a_s}\to v_{b_s}\to w_{i,r-1,s}$.

In a mixed external state $E_{jk}$ with $j\ne k$, a directed path can enter the selector from $K_\Psi$ only in phase $j$ and leave it only in phase $k$. Since deleting the root vertices separates the selector vertices in these two phases, no such path exists.
\end{proof}

\subsection{A perfect matching of $K_\Psi$ and an assignment to $X$}

We now use the selector states of $M$ to construct a perfect matching $N$ of $K_\Psi$ and an assignment $\alpha(M)$ to $X$.

Suppose the $i$th selector is in an external state $E_{jk}$. The two vertices of $K_\Psi$ matched to this selector by $M$ are $b_{i,r-1,j}$ and $w_{i,r-1,k}$. Define $h_i=b_{i,r-1,j}w_{i,r-1,k}$, which belongs to $K_\Psi$ as a vertical edge when $j=k$ and as an edge joining opposite phases in the final slot when $j\ne k$. Let $N$ consist of the edges of $M$ with both endpoints in $K_\Psi$, together with $h_i$ for every selector in an external state. For each selector in an external state, $h_i$ matches precisely the two vertices of $K_\Psi$ that $M$ matches to that selector. Every other vertex of $K_\Psi$, including $w_{i,r-1,j}$ and $b_{i,r-1,k}$ when $j\ne k$, is already matched by an edge of $M\cap E(K_\Psi)$. Since different selectors are attached to different variables, the edges $h_i$ are pairwise disjoint, and $N$ is a perfect matching of $K_\Psi$.

Define $\alpha(M)$ by setting $\alpha_i(M)=s$ when the $i$th selector is in state $I_s$ or $E_{ss}$, and $\alpha_i(M)=0$ when it is in a diagonal or mixed state. In the latter two cases, the choice of $0$ is a convention because the selector state does not specify a single phase.

\begin{theorem}\label{thm:selector-completion}
If $\gamma$ satisfies $\Psi$ and $\gamma_i=s$ whenever the $i$th selector is in state $I_s$ or $E_{ss}$, then $f(G_\Psi,M)\le K_0$.
\end{theorem}

\begin{proof}
By Theorem \ref{thm:core-bound}, $N$ has a forcing set $T\subseteq N$ with $|T|\le R$ that contains every vertical edge $w_{i\ell\gamma_i}b_{i\ell\gamma_i}$ belonging to $N$. If the $i$th selector is in state $E_{ss}$, then $h_i=w_{i,r-1,s}b_{i,r-1,s}$ is a vertical edge of $N$ and $\gamma_i=s$. Since $T$ contains every vertical edge of $N$ in phase $\gamma_i$, we have $h_i\in T$. The two endpoints of $h_i$ are matched by $M$ to the selector, so $h_i\notin M$.

We construct from $T$ a set $S\subseteq M$ and show that it forces $M$. Let $S$ consist of the edges in $T\cap M$, the edge $u_{a_s}b_{i,r-1,s}$ for each selector in state $E_{ss}$, and all edges of $\mathcal R_i(M)$ for $1\le i\le p$. Let $q$ be the number of selectors in a state $E_{ss}$. The $q$ selectors correspond to $q$ distinct edges $h_i=w_{i,r-1,s}b_{i,r-1,s}$ in $T\setminus M$, so $q\le |T\setminus M|$. Before adding the sets $\mathcal R_i(M)$, the construction therefore selects $|T\cap M|+q\le |T|$ edges. Because $M$ is a perfect matching, each of the root vertices $u_o$ and $v_o$ is incident with exactly one edge of $M$, giving $|\mathcal R_i(M)|\le2$ for every $i$. Consequently,
\[
|S|\le |T|+\sum_{i=1}^{p}|\mathcal R_i(M)|\le R+2p=K_0.
\]

Suppose that $D(G_\Psi,M)-V(S)$ contains a directed cycle $C$. Since $\mathcal R_i(M)\subseteq S$ for every $i$, it follows from Lemma \ref{lem:selector-returns} that $C$ cannot lie entirely within a selector or pass through a selector in a diagonal or mixed external state. 

In a state $E_{ss}$, the only directed path through the selector starts at $b_{i,r-1,s}$, which is deleted because $u_{a_s}b_{i,r-1,s}\in S$. The vertex $w_{i,r-1,s}$ cannot lie on $C$ either. Indeed, $M$ matches it to $v_{b_s}$, so its only incoming edge in $D(G_\Psi,M)$ is $v_{b_s}\to w_{i,r-1,s}$. A directed cycle containing $w_{i,r-1,s}$ would therefore have to pass through the selector along the path beginning at $b_{i,r-1,s}$, which has already been deleted. 

In a mixed external state $E_{jk}$, the edges $w_{i,r-1,k}v_{b_k}$ and $u_{a_j}b_{i,r-1,j}$ belong to $M$, while $h_i=w_{i,r-1,k}b_{i,r-1,j}$ belongs to $N\setminus M$. A directed cycle containing $w_{i,r-1,k}$ must enter it from $v_{b_k}$, whereas one containing $b_{i,r-1,j}$ must leave it through $u_{a_j}$. Either case would require a directed passage through the selector between vertices of $K_\Psi$, which Lemma \ref{lem:selector-returns} excludes in state $E_{jk}$. Hence $V(C)\cap V(h_i)=\emptyset$.

It follows that any passage of $C$ through a selector must occur in an internal state $I_s$. In this state, the only directed path through the selector between vertices of $K_\Psi$ is $w_{i,r-1,s}\to v_{b_s}\to u_{a_s}\to b_{i,r-1,s}$, since $\rho_s\in M$ and the two edges joining this path to $K_\Psi$ lie outside $M$. If $w_{i,r-1,s}b_{i,r-1,s}\in N$, then, since the selector is in state $I_s$ and $\gamma_i=s$, this edge belongs to $T\cap M\subseteq S$, so neither of its endpoints lies on $C$. Hence any passage of $C$ must have $w_{i,r-1,s}b_{i,r-1,s}\notin N$. In that case, the vertical edge is directed from $w_{i,r-1,s}$ to $b_{i,r-1,s}$ in $D(K_\Psi,N)$, in the same direction as the passage through the selector.

Since $T\cap M\subseteq S$ and no edge of $T\setminus M$ has an endpoint on $C$, we have $V(C)\cap V(T)=\emptyset$. Replacing each passage of $C$ through a selector in state $I_s$ by the corresponding vertical edge therefore yields a directed closed walk in $D(K_\Psi,N)-V(T)$, and hence a directed cycle in that digraph, contradicting the fact that $T$ forces $N$. Thus $D(G_\Psi,M)-V(S)$ is acyclic, so $S$ forces $M$ by Lemma \ref{lem:alternating} and $f(G_\Psi,M)\le |S|\le K_0$.
\end{proof}

\begin{proposition}\label{prop:max-gap}
The inequality $F(G_\Psi)\ge K_0+1$ holds if and only if there is an assignment $\alpha$ to $X$ such that $\Psi(\alpha,\beta)$ is false for every assignment $\beta$ to $Y$.
\end{proposition}
\begin{proof}
Suppose there is an assignment $\alpha$ to $X$ such that $\Psi(\alpha,\beta)$ is false for every assignment $\beta$ to $Y$. If $M_\alpha$ had a forcing set of size at most $K_0$, Lemma~\ref{lem:selector-canonical} would imply that $\Psi(\alpha,\beta)$ is true for some assignment $\beta$ to $Y$, a contradiction. Hence $f(G_\Psi,M_\alpha)\ge K_0+1$, and therefore $F(G_\Psi)\ge K_0+1$.

Conversely, suppose $F(G_\Psi)\ge K_0+1$ and choose a perfect matching $M$ with $f(G_\Psi,M)\ge K_0+1$. Set $\alpha=\alpha(M)$. If $\Psi(\alpha,\beta)$ were true for some assignment $\beta$ to $Y$, then $\gamma=(\alpha,\beta)$ would satisfy $\Psi$ and have $\gamma_i=s$ whenever the $i$th selector is in state $I_s$ or $E_{ss}$. By Theorem \ref{thm:selector-completion}, this would imply $f(G_\Psi,M)\le K_0$, a contradiction. Thus $\Psi(\alpha,\beta)$ is false for every assignment $\beta$ to $Y$.
\end{proof}

\subsection{Reduction to maximum degree three}

Aoshima et al.~\citep[Section~4]{AoshimaEtAl2026} used the following vertex replacement in their proof that deciding $f(G)\le K$ is $\NP$-complete for bipartite graphs of maximum degree at most three. We apply this replacement and verify that it preserves the forcing number of each perfect matching.

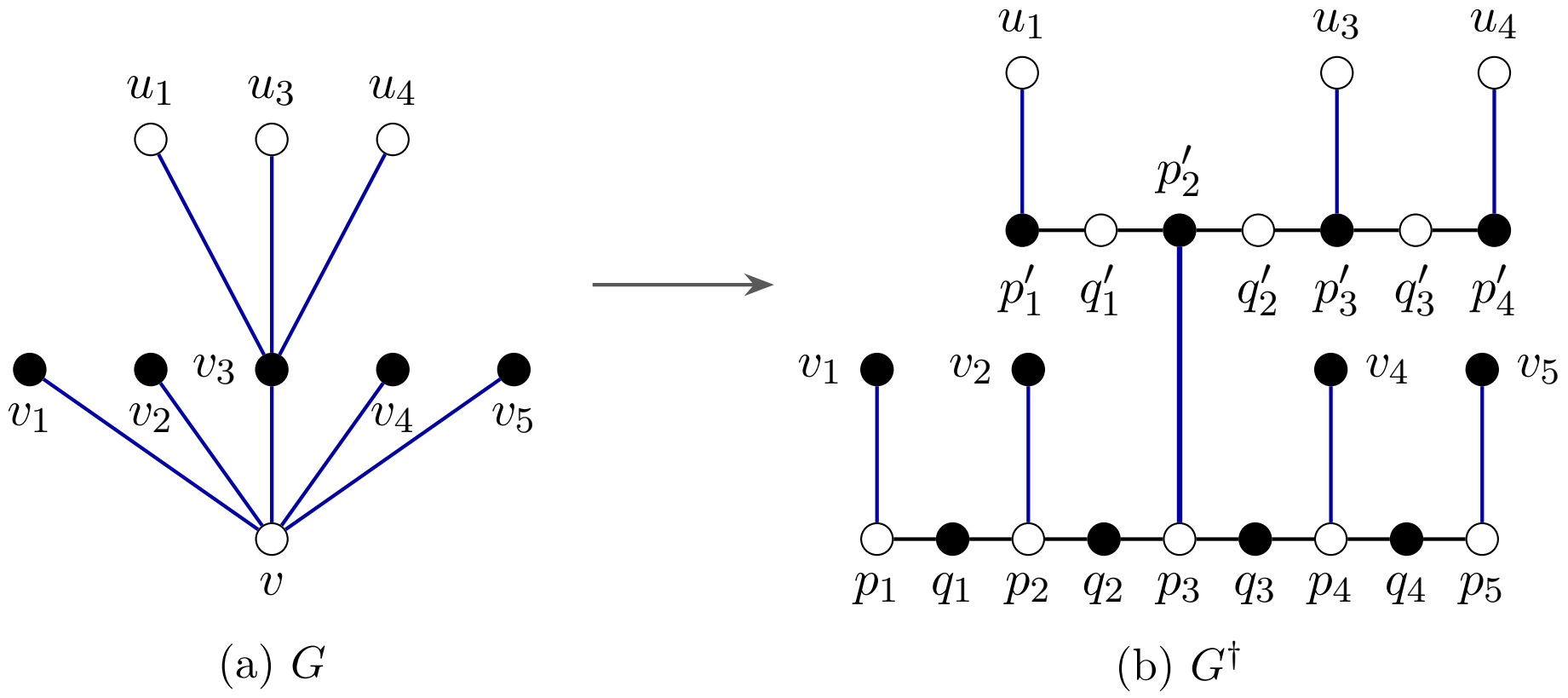
\begin{figure}[ht]
\centering
\begin{tikzpicture}[>=Stealth,white vertex/.style={circle,draw=black,fill=white,minimum size=7pt,inner sep=0pt},black vertex/.style={circle,draw=black,fill=black,minimum size=7pt,inner sep=0pt},scale=0.94]
\node[white vertex,label=below:$v$] (v) at (0,0) {};
\foreach \j/\x in {1/-2,2/-1,4/1,5/2} {
  \node[black vertex,label=below:$v_{\j}$] (old\j) at (\x,1.4) {};
  \draw[blue!65!black,thick] (v)--(old\j);
}
\node[black vertex,label=left:$v_3$] (old3) at (0,1.4) {};
\draw[blue!65!black,thick] (v)--(old3);
\foreach \j/\x in {1/-1,3/0,4/1} {
  \node[white vertex,label=above:$u_{\j}$] (u\j) at (\x,3.3) {};
  \draw[blue!65!black,thick] (old3)--(u\j);
}

\draw[->,gray!70!black,thick] (2.65,2.1)--(4.15,2.1);

\foreach \j/\x in {1/5,2/6.25,3/7.5,4/8.75,5/10} {
  \node[white vertex,label=below:$p_{\j}$] (p\j) at (\x,0) {};
}
\foreach \j/\x in {1/5.625,2/6.875,3/8.125,4/9.375} {
  \node[black vertex,label=below:$q_{\j}$] (q\j) at (\x,0) {};
}
\draw[thick] (p1)--(q1)--(p2)--(q2)--(p3)--(q3)--(p4)--(q4)--(p5);
\foreach \j/\x in {1/5,2/6.25} {
  \node[black vertex,label=left:$v_{\j}$] (new\j) at (\x,1.4) {};
  \draw[blue!65!black,thick] (p\j)--(new\j);
}
\foreach \j/\x in {4/8.75,5/10} {
  \node[black vertex,label=right:$v_{\j}$] (new\j) at (\x,1.4) {};
  \draw[blue!65!black,thick] (p\j)--(new\j);
}
\foreach \j/\x in {1/6.2,3/8.8,4/10.1} {
  \node[black vertex,label=below:$p'_{\j}$] (r\j) at (\x,2.55) {};
}
\node[black vertex,label=above:$p'_2$] (r2) at (7.5,2.55) {};
\foreach \j/\x in {1/6.85,2/8.15,3/9.45} {
  \node[white vertex,label=below:$q'_{\j}$] (t\j) at (\x,2.55) {};
}
\draw[thick] (r1)--(t1)--(r2)--(t2)--(r3)--(t3)--(r4);
\draw[blue!65!black,very thick] (p3)--(r2);
\foreach \j/\x/\point in {1/6.2/r1,3/8.8/r3,4/10.1/r4} {
  \node[white vertex,label=above:$u_{\j}$] (newu\j) at (\x,3.85) {};
  \draw[blue!65!black,thick] (\point)--(newu\j);
}

\node[font=\small] at (0,-1.05) {(a) $G$};
\node[font=\small] at (7.5,-1.05) {(b) $G^\dagger$};
\end{tikzpicture}
\caption{The replacement of adjacent vertices $v$ and $v_3$. The edge $vv_3$ becomes $p_3p'_2$, while edges outside the illustrated neighborhoods are omitted. }\label{fig:degree-five-replacement}
\end{figure}

Let $G$ be a bipartite graph with $\Delta(G)\le5$. For each vertex $v$ of degree $d\in\{4,5\}$, replace $v$ with the path on $2d-1$ new vertices $\langle p_1,q_1,p_2,q_2,\ldots,q_{d-1},p_d\rangle$. List the neighbors of $v$ as $v_1,\ldots,v_d$ in any fixed order, and join $p_j$ to $v_j$ whenever $v_j$ is not replaced. When $v_j$ is also replaced, let $v$ be its $k$th neighbor and join $p_j$ to the vertex $p_k$ in the path replacing $v_j$. Denote by $G^\dagger$ the graph obtained after all vertices of degree four or five have been replaced. The replacement of two adjacent vertices $v$ and $v_3$ in a graph $G$ is illustrated in Fig.~\ref{fig:degree-five-replacement}.

\begin{lemma}\label{lem:degree-reduction}
The graph $G^\dagger$ is bipartite with maximum degree at most three, and it is connected whenever $G$ is connected. There is a bijection $\theta:\MM(G)\to\MM(G^\dagger)$ such that $f(G^\dagger,\theta(M))=f(G,M)$ for every $M\in\MM(G)$.
\end{lemma}

\begin{proof}
Since $G$ is bipartite, color the two bipartition classes of $G$ white and black. For each vertex $v$ that is replaced, give every $p_j$ on its replacement path the original color of $v$ and every $q_j$ the other color. Every edge of $G^\dagger$ then joins vertices of different colors, so $G^\dagger$ is bipartite. Each $p_j$ is incident with one edge corresponding to an edge of $G$ at $v$ and at most two edges of the replacement path, whereas each $q_j$ has degree two. The degrees of vertices that are not replaced remain unchanged, so $\Delta(G^\dagger)\le3$. If $G$ is connected, then $G^\dagger$ is obviously connected.

For each $M\in\MM(G)$, define $\theta(M)$ to contain the edge of $G^\dagger$ corresponding to every edge of $M$. If the edge of $M$ incident with a replaced vertex $v$ joins $v$ to $v_j$, add to $\theta(M)$ the edges in the unique perfect matching of the path replacing $v$ after $p_j$ is deleted. Such a matching exists because the vertices on either side of $p_j$ form paths of even order. These choices make $\theta(M)$ a perfect matching of $G^\dagger$. Conversely, let $N\in\MM(G^\dagger)$. Each $q_j$ must be matched to a vertex $p_k$ on its replacement path. Since that path has $d-1$ vertices $q_j$ and $d$ vertices $p_j$, exactly one $p_j$ is matched by an edge not on the path. The original edges corresponding to the edges of $N$ outside the replacement paths therefore form a perfect matching $M$ of $G$. The edges of $N$ within each replacement path are uniquely determined by its edge incident with $p_j$, so $N=\theta(M)$. Hence $\theta$ is a bijection.

Let $S$ be a forcing set of $M$ with $|S|=f(G,M)$ and let $S^\dagger$ be the set of edges of $G^\dagger$ corresponding to the edges of $S$ under the vertex replacements. By the definition of $\theta$, we have $S^\dagger\subseteq\theta(M)$ and $|S^\dagger|=|S|$. Let $N^\dagger$ be any perfect matching of $G^\dagger$ containing $S^\dagger$. Its corresponding perfect matching $\theta^{-1}(N^\dagger)$ of $G$ contains $S$ and therefore equals $M$. Since $\theta$ is a bijection, $N^\dagger=\theta(M)$. Thus $\theta(M)$ is the unique perfect matching of $G^\dagger$ containing $S^\dagger$, so $S^\dagger$ forces $\theta(M)$ and $f(G^\dagger,\theta(M))\le f(G,M)$.

Conversely, choose a forcing set $S'\subseteq\theta(M)$ of minimum size. For each replaced vertex $v$ whose replacement path contains an edge of $S'$, replace all such edges in $S'$ by the edge of $\theta(M)$ corresponding to the edge of $M$ incident with $v$. Let $S''$ be the resulting set, with repeated edges counted once. If $vv_j\in M$, its corresponding edge in $\theta(M)$ matches $p_j$ outside the path replacing $v$, leaving a unique matching on the remaining vertices of that path. Thus every perfect matching containing $S''$ also contains the path edges removed from $S'$ when forming $S''$, as well as the edges of $S'$ retained in $S''$. Hence $S''$ forces $\theta(M)$ and $|S''|\le |S'|$. Every edge of $S''$ now corresponds to an edge of $G$. Let $S_0\subseteq M$ consist of these corresponding edges. If $N_0\in\MM(G)$ contains $S_0$, then $\theta(N_0)$ contains $S''$ and therefore equals $\theta(M)$. Since $\theta$ is injective, $N_0=M$, so $S_0$ forces $M$ and $f(G,M)\le |S_0|=|S''|\le |S'|=f(G^\dagger,\theta(M))$.
\end{proof}

\begin{proof}[Proof of Theorem \ref{thm:main-max}]
Given a source formula $\Psi$, construct $G_\Psi$ and apply the vertex replacement to obtain $G_\Psi^\dagger$. By Lemma \ref{lem:degree-reduction}, this replacement induces a bijection $\theta:\MM(G_\Psi)\to\MM(G_\Psi^\dagger)$ satisfying $f(G_\Psi^\dagger,\theta(M))=f(G_\Psi,M)$ for every $M\in\MM(G_\Psi)$. Consequently, $F(G_\Psi^\dagger)=F(G_\Psi)$.
By Proposition \ref{prop:max-gap}, $F(G_\Psi^\dagger)\ge K_0+1$ if and only if the quantified formula $\exists X\,\forall Y\,\neg\Psi(X,Y)$ is true.
Moreover, both graph constructions take polynomial time. Since $G_\Psi$ is connected, matchable, and bipartite, it follows from Lemma \ref{lem:degree-reduction} that $G_\Psi^\dagger$ has these properties and maximum degree at most three. Thus, the construction reduces the $\STwo$-complete problem $\mathcal Q$ of deciding whether $\exists X\,\forall Y\,\neg\Psi(X,Y)$ is true to $\MF$ on connected matchable bipartite graphs of maximum degree at most three. Since $\MF$ belongs to $\STwo$ by Proposition \ref{prop:membership}, the theorem follows.
\end{proof}

\section{The maximum anti-forcing number}\label{sec:max-antiforcing}

We prove that $\MAF$ is $\STwo$-complete by reducing from $\MF$, whose $\STwo$-completeness was established in Section \ref{sec:max-forcing}. Aoshima et al.~\citep[Section~3.1, Theorem~1]{AoshimaEtAl2026} used the following edge subdivision to reduce the forcing problem for a prescribed perfect matching to the corresponding anti-forcing problem while preserving the size bound. 

Let $G$ be a matchable graph. For each edge $e=uv$ of $G$, introduce two new vertices $x_e,y_e$ and replace $e$ by the path $\langle u,x_e,y_e,v\rangle$. Denote the resulting graph by $G^{(3)}$ and the middle edge of this path by $e^\circ=x_ey_e$.

\begin{lemma}\label{lem:anti-transfer}
There is a bijection $\phi:\MM(G)\to\MM(G^{(3)})$ such that $\af(G^{(3)},\phi(M))=f(G,M)$ for every $M\in\MM(G)$. Moreover, if $G$ is connected and bipartite with $\Delta(G)\leq 3$, then $G^{(3)}$ has the same properties.
\end{lemma}
\begin{proof}
For each $M\in\MM(G)$, define $\phi(M)$ by taking both end edges $ux_e$ and $y_ev$ of the path replacing $e=uv$ when $e\in M$, and its middle edge $e^\circ$ when $e\notin M$. The resulting edge set covers every vertex of $G^{(3)}$ exactly once and is therefore a perfect matching. Conversely, let $M'\in\MM(G^{(3)})$. On each replacement path $\langle u,x_e,y_e,v\rangle$, either $x_e$ and $y_e$ are matched to each other, or they are matched to $u$ and $v$, respectively. Define $M=\{e=uv\in E(G):\{ux_e,y_ev\}\subseteq M'\}$. Every vertex $v\in V(G)$ is incident with exactly one end edge of $M'$, so exactly one edge of $M$ is incident with $v$. Thus $M$ is a perfect matching of $G$, and the choices on the replacement paths give $M'=\phi(M)$.

Let $S\subseteq M$ be a forcing set of $M$ with $|S|=f(G,M)$ and let $A=\{e^\circ:e\in S\}\subseteq E(G^{(3)})\setminus\phi(M)$. Every perfect matching of $G^{(3)}-A$ corresponds to a perfect matching of $G$ containing $S$, and hence equals $\phi(M)$. Thus $\af(G^{(3)},\phi(M))\le f(G,M)$.

Conversely, let $A\subseteq E(G^{(3)})\setminus\phi(M)$ be an anti-forcing set of $\phi(M)$ with $|A|=\af(G^{(3)},\phi(M))$. Form $A_0$ from $A$ by retaining all middle edges in $A$ and replacing each end edge $a \in A$ with $f^\circ$, where $u \in V(G)$ is the endpoint of $a$ in $G$ and $f$ is the unique edge of $M$ incident with $u$, counting repeated edges once. For each $f\in M$, the matching $\phi(M)$ uses the two end edges of the path replacing $f$ rather than $f^\circ$, so $A_0\subseteq E(G^{(3)})\setminus\phi(M)$ and $|A_0|\le |A|$. 

Let $N'$ be any perfect matching of $G^{(3)}-A_0$. If $a\in A$ is an end edge incident with $u$, then $f^\circ\in A_0$, so $N'$ uses both end edges of the path replacing $f$ and cannot contain $a$. Every middle edge of $A$ remains in $A_0$, so $N'$ contains no edge of $A$. Thus, $N'$ is also a perfect matching of $G^{(3)}-A$ and must equal $\phi(M)$. Since $\phi(M)$ itself avoids $A_0$, it is the unique perfect matching of $G^{(3)}-A_0$. Thus $A_0$ is an anti-forcing set of $\phi(M)$, and it contains only middle edges.

Let $S_0=\{f\in M:f^\circ\in A_0\}$ and let $N\in\MM(G)$ contain $S_0$. For every $f^\circ\in A_0$, we have $f\in S_0\subseteq N$, so $f^\circ\notin\phi(N)$. Hence $\phi(N)$ is a perfect matching of $G^{(3)}-A_0$. Since $A_0$ is an anti-forcing set of $\phi(M)$, $\phi(M)$ is the unique perfect matching of this graph, giving $\phi(N)=\phi(M)$ and therefore $N=M$. Thus $S_0$ forces $M$, and $f(G,M)\le |S_0|=|A_0|\le |A|=\af(G^{(3)},\phi(M))$. If $G$ is connected, then $G^{(3)}$ is obviously connected. A bipartition of $G$ extends to $G^{(3)}$ because every replacement path has odd length. The degrees of the original vertices remain unchanged, while each new vertex has degree two, so $\Delta(G^{(3)})\le\max\{\Delta(G),2\}$.
\end{proof}

\begin{proof}[Proof of Theorem \ref{thm:main-antimax}]
Given an instance $\Psi$ of $\mathcal Q$, construct $G_\Psi$ and obtain $G_\Psi^\dagger$ by the vertex replacement used in the proof of Theorem \ref{thm:main-max}. Subdividing each edge of $G_\Psi^\dagger$ twice gives the graph $(G_\Psi^\dagger)^{(3)}$. Applying Lemma \ref{lem:anti-transfer} to $G_\Psi^\dagger$ and Lemma \ref{lem:degree-reduction} to $G_\Psi$, we obtain $\Af\bigl((G_\Psi^\dagger)^{(3)}\bigr)=F(G_\Psi^\dagger)=F(G_\Psi)$. 

Moreover, by Proposition \ref{prop:max-gap}, the resulting graph has maximum anti-forcing number at least $K_0+1$ if and only if the quantified formula $\exists X\,\forall Y\,\neg\Psi(X,Y)$ is true. Both reductions take polynomial time and produce a connected matchable bipartite graph of maximum degree at most three. This reduces $\mathcal Q$ to $\MAF$ under the stated restrictions. Since $\MAF$ belongs to $\STwo$ by Proposition \ref{prop:membership}, the theorem follows.
\end{proof}

\begin{corollary}\label{cor:complements}
Each of the decision problems $F(G)\le K$ and $\Af(G)\le K$ is $\PTwo$-complete on connected matchable bipartite graphs of maximum degree at most three. Each of the decision problems $\gf(G)\ge K$ and $\cf(G)\ge K$ is $\PTwo$-complete on connected matchable bipartite graphs of maximum degree at most five.
\end{corollary}

\begin{proof}
The inequalities $F(G)\le K$ and $\Af(G)\le K$ are the negations of $F(G)\ge K+1$ and $\Af(G)\ge K+1$, respectively. For $K\ge 1$, the inequalities $\gf(G)\ge K$ and $\cf(G)\ge K$ are the negations of $\gf(G)\le K-1$ and $\cf(G)\le K-1$, respectively. For $K=0$, both $\gf(G)\ge K$ and $\cf(G)\ge K$ hold automatically. Thus all four problems belong to $\PTwo$.

For $\PTwo$-hardness, reduce from $\overline{\mathcal Q}$ using the same graph constructions. Replace the threshold $K_0+1$ by $K_0$ for $F(G)$ and $\Af(G)$, and increase the threshold by one for $\gf(G)$ and $\cf(G)$.
\end{proof}

\section{Concluding remarks}\label{sec:conclusion}
In this paper, we have shown that deciding $\gf(G)\le K$ and $\cf(G)\le K$ is $\STwo$-complete on connected matchable bipartite graphs of maximum degree at most five, while deciding $F(G)\ge K$ and $\Af(G)\ge K$ is $\STwo$-complete even on connected matchable bipartite graphs of maximum degree at most three. For $F(G)\ge K$ and $\Af(G)\ge K$, one must find a perfect matching for which no forcing or anti-forcing set, respectively, has fewer than $K$ edges. For global forcing, a chosen edge set must distinguish every pair of perfect matchings, whereas for complete forcing, its intersection with each perfect matching must force that matching. Consequently, each of the four decision problems is at least as hard under polynomial-time reductions as the known $\NP$-complete problems of deciding $f(G)\le K$ and $\af(G)\le K$. 

It remains to determine whether the maximum degree bound of five for $\GF$ and $\CF$ can be lowered. On planar bipartite graphs, the minimax theorems of Pachter and Kim~\citep{PachterKim1998} and Lei et al.~\citep{LeiYehZhang2016} yield polynomially verifiable certificates for $\MF$ and $\MAF$, respectively, placing both problems in $\NP$. The exact complexity of all four problems on planar bipartite graphs remains open. It would also be interesting to determine on which subclasses $\gf(G)$ and $\cf(G)$ equal the maximum numbers of pairwise edge-disjoint conformal cycles and pairwise edge-disjoint frames of conformal cycles, respectively.

\bibliographystyle{elsarticle-num-alpha} 
\bibliography{ref}
\end{document}